%% file: main.tex
\documentclass[journal]{IEEEtran}
\usepackage{amsmath,amssymb,amsfonts}
\usepackage{algorithm}
\usepackage{array}
\usepackage[caption=false,font=normalsize,labelfont=sf,textfont=sf]{subfig}
\usepackage{textcomp}
\usepackage{stfloats}
\usepackage{url}
\usepackage{verbatim}
\usepackage{graphicx}
\usepackage{cite}
\usepackage{algpseudocode}
\usepackage{xcolor}
\usepackage{booktabs}
\usepackage{microtype}
\usepackage{bm}
\usepackage{tikz}
\usetikzlibrary{arrows.meta, positioning, calc, backgrounds}

\begin{document}

\title{Model-Based Rolling Bearing Fault Detection at Low SNRs}
\author{Jonas~Zschetzsche,
Maximilian~Weimar,
Daniel~Guger,
Sebastian~Schertler,
Stefan~Schuster,
Stefan~Scheiblhofer,
Johann~Reisinger,
Stefan~Rotter,
Mario~Huemer,
and~Oliver~Lang%
\thanks{J.~Zschetzsche, D.~Guger, S.~Schertler, and O.~Lang are with the Institute of Signal Processing and the Christian Doppler Laboratory for Steel Industry Signal Processing and Machine Learning, Johannes Kepler University Linz, Linz, Austria.}%
\thanks{M.~Huemer is with the Institute of Signal Processing, Johannes Kepler University Linz, Linz, Austria.}%
\thanks{M.~Weimar and S.~Rotter are with the Institute for Theoretical Physics, Vienna University of Technology (TU Wien), Vienna, Austria.}%
\thanks{S.~Schuster, S.~Scheiblhofer, and J.~Reisinger are with voestalpine Stahl GmbH, Linz, Austria.}%
\thanks{This work has been submitted to the IEEE for possible publication. Copyright may be transferred without notice, after which this version may no longer be accessible.}%
}

\maketitle

\begin{abstract}
\input{abstract}
\end{abstract}


\section{Introduction}
\input{intro}

\section{Methods}
\input{theory}

\section{Performance Evaluation}
\input{case_study}
\section{Conclusion}
\input{conclusion}

\section*{Acknowledgments}
\input{acknowledgements}

{
\appendices
\input{appendix}

 }

\bibliographystyle{IEEEtranDOI}
\bibliography{literature.bib}
\end{document}

%% file: abstract.tex
Detecting faults in rolling bearings as early as possible is a central problem in industrial condition monitoring. 
Deriving optimal or near-optimal end-to-end detectors from first principles is challenging:
Fault signals are inherently stochastic, with timing jitter and amplitude fluctuations, and the background noise is heavy-tailed.
In addition, many parameters are unknown, including the carrier frequency band, the load zone shape, and the noise coloration.
Existing solutions, most notably envelope analysis and its variants, are typically motivated by general statistical indicators, such as cyclostationary measures and kurtosis, rather than formal hypothesis testing.
In this work, we derive a model-based detector for early-stage rolling bearing faults by combining likelihood marginalization with the generalized locally optimum test.
The resulting detector naturally separates into two stages: generalized envelope extraction and parameter optimization, revealing strong parallels to conventional envelope analysis.
Crucially, this framework not only provides a principled approach to carrier frequency band selection, a longstanding challenge in this field, but also enables flexible signal envelope parameterization and optimization.
Experiments with synthetic and real-world data show that the performance of our detector surpasses that of conventional envelope analysis approaches, while remaining interpretable and computationally efficient.

%% file: intro.tex
\IEEEPARstart{D}{etecting} weak signals with unknown parameters, formally framed as composite hypothesis testing, remains a foundational challenge in signal processing \cite{Kay1998Detection}. 
In fields such as radar and telecommunications, signals are often engineered to adhere to structured models, facilitating the derivation of signal detectors from the basic principles of hypothesis testing \cite{VanTrees2013Detection}.
When applying the generalized likelihood ratio test (GLRT) in these cases, unknown scaling parameters can frequently be replaced by closed-form estimates, leading to efficient and optimal algorithms such as the matched subspace detectors \cite{Scharf1991,scharf1994matched}. 
Even when dealing with non-Gaussian distributions for which closed-form solutions are elusive, one can resort to the locality assumption (low signal-to-noise ratio (SNR)) to derive score-based tests, such as the locally optimum (LO) test \cite{Kassam1988Signal} or the Rao test \cite{RadhakrishnaRao1948,zschetzsche2026detection}. 
For structurally simple signals, these approaches yield computationally efficient expressions that maintain asymptotic optimality in the low SNR regime \cite{Kay1998Detection}.

In bearing fault detection, the signal of interest cannot be tailored for optimal detection, as the target phenomenon is, by definition, an unintended imperfection. 
It was recognized early on \cite{mcfadden1984model,mccormick1998cyclostationarity,capdessus2000cyclostationary,antoniadis2001cyclostationary,antoni2002differential} that fault signatures deviate from strict first-order periodicity and are more accurately modeled as cyclostationary for several reasons. 
For inner race and rolling element faults, the fault impacts are amplitude-modulated as the defect rotates through the bearing's load zone \cite{mcfadden1984model,randall2011rolling}. 
Furthermore, the signals generated by any defect, including outer race faults, are inherently stochastic.
The randomness induced by internal clearances and micro-slip leads to random excitation amplitudes and timing jitter. 
The resulting models are therefore too complex for standard, closed-form hypothesis tests, especially in non-Gaussian, colored noise.

To bypass the intractability of a direct hypothesis test, one typically relies on building a feature extraction pipeline centered around envelope analysis \cite{McFadden1984vibration,randall2011rolling}, a seminal method for diagnosing faults in rotating machinery that is intrinsically linked to second-order cyclostationarity \cite{randall2001relationship}. 
As the raw fault signal is inherently stochastic \cite{antoni2003stochastic}, working with the signal's envelope, which is directly linked to the instantaneous signal power, significantly simplifies the process of finding informative features.
Fault diagnosis typically relies on the envelope's magnitude spectrum, commonly referred to as the envelope spectrum, which reveals a distinct multiharmonic structure in the presence of periodic random faults \cite{randall2011rolling}.

However, the raw envelope spectrum is highly susceptible to noise. 
To enhance sensitivity, the signal is typically first passed through a narrowband filter centered around a structural resonance excited by the fault impacts.
Because this resonance band is rarely known a priori, estimating it from the data, commonly referred to as demodulation band selection, has become a significant focus in the literature.
The so-called kurtogram \cite{antoni2006spectral_app}, based on the spectral kurtosis \cite{antoni2006spectral}, was one of the first systematic approaches to this problem.
With access to a computationally efficient implementation \cite{antoni2007fast}, it remains one of the most widely used band selection techniques in practice.
The kurtogram is representative of the so-called blind band selection methods, which do not take into account the fault's (cyclic) period.
Other prominent blind band selection methods are the protrugram \cite{barszcz2011novel}, the infogram \cite{antoni2016infogram}, and the autogram \cite{moshrefzadeh2018autogram}, which are all linked with the kurtosis, and techniques based on the Gini index \cite{miao2022practical,chen2022igigram,chen2023full,meng2023maximum}.

More recently, targeted band selection methods have emerged as the state of the art \cite{smith2019optimal} by integrating the cyclic fault period into the selection process. 
A primary example is the ratio of cyclic content (RCC) \cite{borghesani2014relationship}, which sums up the envelope spectrum in a narrow band of cyclic frequencies close to the fault's harmonics, normalized by the total energy. 
A similar approach is the ICS2 \cite{borghesani2014relationship}, an established indicator for detecting second-order cyclostationarity, which maximizes over distinct cyclic frequencies rather than summing them. 
Interestingly, extracting a test statistic in this manner is not merely a heuristic, but is closely related to the local expansion of the GLRT for testing whether the variance of an uncorrelated Gaussian sequence is constant or periodic in time \cite{antoni2019statistical}. 
However, the Gaussian noise assumption underlying the RCC and ICS2 often yields detectors that are highly susceptible to outliers. 
This limitation has prompted the development of more robust targeted indices such as the distcsgram \cite{ni2019rolling}, the log-cycligram (LCgram) \cite{smith2019optimal}, and the PESOgram \cite{chen2023product}, alongside many other recent variations \cite{xu2016envelope,mauricio2020bearing,zhang2021novel,cheng2022improved,Zhang2022Harmo,zhang2025ackgram,wang2024seackgram,liu2025abnormal}, not all of which are robust to outliers.

In parallel to these signal processing advances, purely data-driven approaches have gained popularity for fault classification directly from raw vibration data \cite{jia2016deep,zhang2018deep,zhao2019deep,lei2020applications}. 
However, they require representative labeled fault data, which is rarely available a priori, and frequently take shortcuts like memorizing test-rig transfer functions rather than modeling the underlying fault mechanics \cite{smith2015rolling,hendriks2022towards,vieira2026towards}.
Because industrial condition monitoring requires training-free deployment and physical interpretability, we focus exclusively on model-based bearing fault detection.

Yet, even within classical signal processing, the continual development of new diagnostic indicators highlights a fundamental limitation: they are typically designed heuristically and in isolation from the rest of the processing chain, rather than derived jointly from an explicit model of the fault signal and noise.
To close this gap, we formulate bearing fault detection as a composite hypothesis test and derive an end-to-end detector based on LO testing \cite{Kassam1988Signal,song2002advanced}.

\begin{figure}[!t]
  \centering
  \input{figs/fig_intro}
  \caption{Considered bearing fault model. Impacts with random amplitudes and timing, modulated by the load zone (dashed orange), excite an impulse response $h[n]$. The resulting fault signal $s[n]$ (blue), scaled by $\theta$, is buried in colored, heavy-tailed noise $w[n]$.}
  \label{fig:intro}
\end{figure}
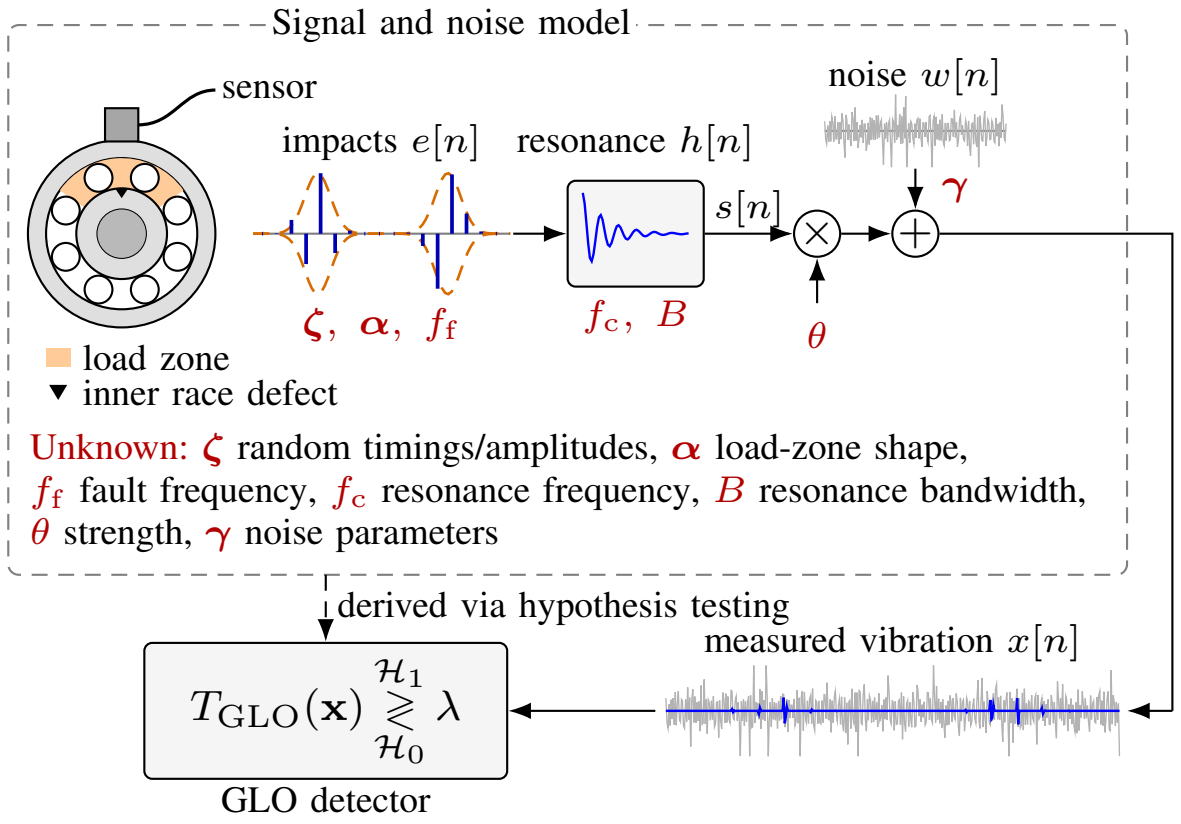

The presence of nuisance parameters, such as carrier frequency and load zone shape, exclusively under the alternative (signal present) hypothesis precludes the direct application of standard LO tests. 
To overcome this, we utilize a generalized LO (GLO) test based on Davies’ technique \cite{davies1977hypothesis,davies1987hypothesis}, which maximizes the LO statistic over these parameters.
This theoretically grounded framework provides a systematic way to handle non-Gaussian noise distributions and yields a test statistic tailored to the asymptotic weak signal regime.

Unlike \cite{antoni2019statistical} (white Gaussian noise) and the generic weak signal detector of \cite{zschetzsche2026detection}, the GLO detector accounts for colored non-Gaussian noise and the modulated, cyclostationary structure of bearing faults.

The main contributions of this work are summarized as follows:
\begin{itemize}
    \item We formalize rolling bearing fault detection as a composite hypothesis testing problem and solve it by combining GLO detection with likelihood marginalization.
    \item We provide practical assumptions and approximations that lead to simple expressions for the resulting detection statistic, showing strong parallels to conventional envelope analysis.
    \item We propose practical approaches to solve the optimization problems.
    \item We compare the proposed detectors with state-of-the-art detectors based on envelope analysis using both simulated and real-world data.\footnote{Code to reproduce all results: \\\url{https://github.com/jonaszschetzsche-lgtm/glo-bearing-detection-paper}\\real-world dataset: \url{https://doi.org/10.5281/zenodo.25047778}.}
\end{itemize}

%% file: figs/fig_intro.tex
% fig_intro.tex -- Fig. 1 (system model), single column.
% Preamble needs: \usepackage{amsmath,amssymb,tikz}
%                 \usetikzlibrary{arrows.meta,backgrounds}
% Waveforms come from fig_intro_signals.tex (make_fig_intro_signals.py, paper simulator).
% Notation follows the paper: x = theta*s + w (1), s[n] = h[n]*e[n] (2),
% zeta: random impact variations, alpha/f_f: envelope (4), h(f_c,B),
% w ~ p_w(w;gamma) (6). Threshold is lambda (gamma = noise parameters).
\input{figs/fig_intro_signals}
\begin{tikzpicture}[
  font=\footnotesize,
  >={Latex[length=1.5mm,width=1.1mm]},
  unk/.style={text=red!70!black, font=\scriptsize},
  blk/.style={draw, rounded corners=1.5pt, fill=gray!8, align=center},
  op/.style={draw, circle, inner sep=0pt, minimum size=0.3cm, fill=white},
  lbl/.style={font=\scriptsize, inner sep=1pt},
  impact/.style={blue!70!black, line width=0.7pt},
  wave/.style={black!30, line width=0.25pt},
  fault/.style={blue, line width=0.45pt},
  loadzone/.style={fill=orange!40},
  envelope/.style={densely dashed, orange!85!black, line width=0.5pt},
]

%% ---------------------------------------------------- bearing with sensor
\begin{scope}[shift={(0.65,0)}]
  \fill[gray!25, even odd rule] (0,0) circle (0.62) (0,0) circle (0.5);
  \draw (0,0) circle (0.62) (0,0) circle (0.5);
  % load zone at the top: the rail pushes wheel and axle up into the fixed housing
  \fill[loadzone] (35:0.5) arc (35:145:0.5) -- (145:0.3) arc (145:35:0.3) -- cycle;
  \fill[gray!25, even odd rule] (0,0) circle (0.3) (0,0) circle (0.16);
  \draw (0,0) circle (0.3) (0,0) circle (0.16);
  \fill[gray!55] (0,0) circle (0.16);
  \foreach \a in {0,45,...,315} \draw[fill=white] (\a+22.5:0.4) circle (0.092);
  \fill (82:0.3) -- (90:0.235) -- (98:0.3) -- cycle;              % defect
  % accelerometer on the outer race
  \draw[fill=gray!70] (-0.11,0.61) rectangle (0.11,0.83);
  \draw[line width=0.6pt] (0.11,0.72) .. controls (0.35,0.72) and (0.4,0.95) .. (0.62,0.95);
  \node[lbl, anchor=west] at (0.62,0.95) {sensor};
  % key below the bearing (no leader lines across the drawing)
  \fill[loadzone] (-0.5,-0.76) rectangle (-0.34,-0.88);
  \node[lbl, anchor=west] at (-0.3,-0.82) {load zone};
  \fill (-0.48,-1.0) -- (-0.36,-1.0) -- (-0.42,-1.1) -- cycle;
  \node[lbl, anchor=west] at (-0.3,-1.05) {inner race defect};
\end{scope}

%% ------------------------------------------------- impacts e[n], cf. (2)
\begin{scope}[shift={(1.52,0)}]
  \draw[gray] (0,0) -- (1.7,0);
  \draw[envelope] plot coordinates {\figIntroEnvelope};
  \draw[envelope] plot coordinates {\figIntroEnvelopeNeg};
  \figIntroImpacts
  \node[lbl] at (0.85,0.6) {impacts $e[n]$};
  \node[unk] at (0.85,-0.6) {$\boldsymbol{\zeta},\ \boldsymbol{\alpha},\ f_\mathrm{f}$};
\end{scope}

%% --------------------------------------------------------- resonance h[n]
\node[blk, minimum width=0.9cm, minimum height=0.7cm] (h) at (4.05,0) {};
\draw[fault, shift={(3.7,0)}] plot coordinates {\figIntroImpulse};
\node[lbl] at (4.05,0.6) {resonance $h[n]$};
\node[unk] at (4.05,-0.55) {$f_\mathrm{c},\ B$};
\draw[->] (3.24,0) -- (h.west);

%% ------------------------------------------------------ theta*s[n] + w[n]
\node[op] (mul) at (5.25,0) {$\times$};
\node[op] (add) at (5.9,0) {$+$};
\draw[->] (h.east) -- node[lbl, above] {$s[n]$} (mul.west);
% theta from below (unknowns sit below their element, like f_c, B)
\draw[<-] (mul.south) -- ++(0,-0.3) node[unk, below] {$\theta$};
\draw[->] (mul.east) -- (add.west);

% noise from above: name above the realization, gamma below it next to the arrow
\begin{scope}[shift={(5.3,0.68)}]
  \draw[gray] (0,0) -- (1.2,0);
  \draw[wave] plot coordinates {\figIntroNoise};
  \node[lbl] at (0.6,0.36) {noise $w[n]$};
\end{scope}
\draw[->] (5.9,0.43) -- (add.north);
\node[unk, anchor=west] at (5.95,0.29) {$\boldsymbol{\gamma}$};

%% ------------------------------------------------------ model bounding box
% legend: unknowns in red, explained in words
\node[lbl, anchor=north west, text width=7.2cm, align=left] (legend) at (0.0,-1.28) {
  \textcolor{red!70!black}{Unknown:}
  \mbox{\textcolor{red!70!black}{$\boldsymbol{\zeta}$} random timings/amplitudes},
  \mbox{\textcolor{red!70!black}{$\boldsymbol{\alpha}$} load-zone shape},
  \mbox{\textcolor{red!70!black}{$f_\mathrm{f}$} fault frequency},
  \mbox{\textcolor{red!70!black}{$f_\mathrm{c}$} resonance frequency},
  \mbox{\textcolor{red!70!black}{$B$} resonance bandwidth},
  \mbox{\textcolor{red!70!black}{$\theta$} strength},
  \mbox{\textcolor{red!70!black}{$\boldsymbol{\gamma}$} noise parameters}};
\coordinate (mb) at ([yshift=-3pt]legend.south);        % bottom of the model box
\coordinate (row) at ([yshift=-0.9cm]mb);               % detector row
\begin{scope}[on background layer]
  \draw[densely dashed, gray, rounded corners=2pt] (-0.1,1.38) rectangle (7.3,0 |- mb);
\end{scope}
\node[lbl, fill=white, anchor=west] at (1.6,1.38) {Signal and noise model};

%% ------------------------------------------------------ measurement x[n]
\draw (add.east) -- (7.6,0) -- (7.6,0 |- row);
\draw[->] (7.6,0 |- row) -- (7.3,0 |- row);
\begin{scope}[shift={(4.25,0 |- row)}]
  \draw[gray] (0,0) -- (3.0,0);
  \draw[wave] plot coordinates {\figIntroX};
  \draw[fault] plot coordinates {\figIntroS};
  \node[lbl] at (1.5,0.45) {measured vibration $x[n]$};
\end{scope}

%% ------------------------------------------------------------ GLO detector
\node[blk, minimum width=2.4cm, minimum height=0.8cm, inner sep=2pt] (det) at (2.0,0 |- row)
  {$T_\mathrm{GLO}(\mathbf{x}) \mathop{\gtrless}\limits^{\mathcal{H}_1}_{\mathcal{H}_0} \lambda$};
\node[lbl, anchor=north] at (det.south) {GLO detector};
\draw[->] (4.18,0 |- row) -- (det.east);
\draw[->, densely dashed] (det.north |- mb) -- (det.north)
  node[lbl, midway, right, xshift=1pt] {derived via hypothesis testing};
\end{tikzpicture}

%% file: theory.tex
\subsection{Data Modeling and Parameterization}\label{subsec:datamodel}
Let $N$ denote the data record length, and let $\mathbf{x}=[x[0],x[1],\dots,x[N-1]]^T\in\mathbb{R}^N$ be the measurement vector containing samples from a vibration sensor, see Fig.~\ref{fig:intro}. In this section, all frequencies are normalized by the sampling rate.
Similarly, let $\mathbf{s}$ and $\mathbf{w}$ represent the fault signal and noise vectors, respectively.
The measurement is modeled as
\begin{equation}
    \mathbf{x}=\theta\mathbf{s}+\mathbf{w},
    \label{equ:data_model}
\end{equation}
where $\theta\geq0$ is an unknown, scalar signal strength parameter.

The signal component $s[n]$ is modeled as the response of a linear time-invariant system, characterized by an impulse response $h[n]$, to an impulsive excitation sequence $e[n]$, such that
\begin{equation}
    s[n]=h[n]\ast e[n] = \sum_{k} h[k]e[n-k].
    \label{equ:signal}
\end{equation}
To formalize the stochasticity of the fault impacts, we group the random variations underlying the excitation sequence $e[n]$ into a random vector $\boldsymbol{\zeta}$. 
While the exact definition of $e[n]$ depends on the nature of the fault, an explicit characterization of $\boldsymbol{\zeta}$ is not required here.
Instead, subsequent derivations rely solely on the assumptions $\mathbb{E}_{\boldsymbol{\zeta}}\{\mathbf{s}\}=\mathbf{0}$ 
and 
\begin{equation}
    \mathbf{C}_\mathbf{s}:=\mathbb{E}_{\boldsymbol{\zeta}}\{\mathbf{s}\mathbf{s}^T\}=\mathbf{H}\mathbf{D}\mathbf{H}^T.
    \label{equ:cov_decomp}
\end{equation}
Here, $\mathbf{H}$ is a Toeplitz filter matrix constructed from $h[n]$, and $\mathbf{D}$ is a diagonal matrix with a non-negative diagonal $\mathbf{d}\geq\mathbf{0}$, where $\mathbf{d}$ can be interpreted as the signal's squared envelope and the non-negativity constraint ensures that the signal's covariance matrix $\mathbf{C}_\mathbf{s}$ remains positive semidefinite. 
These assumptions hold for virtually any reasonable bearing fault model, as fault signatures are inherently stochastic, and transients from distinct impact events are practically uncorrelated (diagonal matrix $\mathbf{D}$).
A detailed mathematical justification is provided in Appendix~\ref{app:cov_derivation}, where the covariance matrices associated with common excitation models are explicitly computed.

Deriving a detector through composite hypothesis testing requires parameterizing all unknowns in $\mathbf{s}$ and $\mathbf{w}$.
Regarding the signal component, the impulse response $h[n]$ is conventionally modeled as a bandpass filter parameterized by the carrier frequency $f_\mathrm{c}$ and bandwidth $B$, which jointly dictate the structure of $\mathbf{H}=\mathbf{H}(f_\mathrm{c},B)$. 
The diagonal vector $\mathbf{d}$ depends on the bearing geometry \cite{randall2011rolling} (inner race, outer race, or rolling element), defect topography (e.g., a localized spall \cite{sawalhi2008simulating1} versus extended surface roughness \cite{sawalhi2008simulating2}), and complex physical interactions such as timing jitter, load zone distribution, and micro-slip.
To maintain mathematical generality and simplicity, we adopt the standard linear model 
\begin{equation}
    \mathbf{d} = \boldsymbol{\Phi}\boldsymbol\alpha.
    \label{equ:diag_param_linear}
\end{equation}
Here, the matrix $\boldsymbol{\Phi}=\boldsymbol{\Phi}(f_\mathrm{f}, f_\mathrm{m}) \in \mathbb{R}^{N \times q}$ spans the excitation variance subspace, governed by the fault frequency $f_\mathrm{f}$ and, optionally, the modulation frequency $f_\mathrm{m}$, while $\boldsymbol\alpha$ is the corresponding vector of scaling parameters. 
For notational compactness, all unknown deterministic signal parameters are grouped into a single vector $\boldsymbol{\eta}=[\boldsymbol\alpha^T,f_\mathrm{f},f_\mathrm{c},B]^T$. 
Note that, here, $f_\mathrm{m}$ is assumed known (usually via measurements of the shaft frequency), whereas $f_\mathrm{f}$ remains unknown within a narrow interval due to micro-slip.

Although the linear model \eqref{equ:diag_param_linear} can capture modulations, doing so requires a high parameter dimensionality $q$, which inherently leads to noise accumulation in the test statistic and degrades the discriminative power against background noise \cite{scharf1994matched}. 
To mitigate this, we propose the bilinear model
\begin{equation}
    \mathbf{d}=(\boldsymbol{\Phi}_\mathrm{f}\boldsymbol\alpha_\mathrm{f}) \odot (\boldsymbol{\Phi}_\mathrm{m}\boldsymbol\alpha_\mathrm{m}),
    \label{equ:diag_param_bilinear}
\end{equation}
where $\odot$ denotes element-wise multiplication, and $\boldsymbol{\Phi}_\mathrm{f}(f_\mathrm{f})$ and $\boldsymbol{\Phi}_\mathrm{m}(f_\mathrm{m})$ span the fault and modulation subspaces, respectively.
By decoupling these components, the parameter count scales with the sum of the individual subspace dimensions rather than their product.
While bilinear models capture modulated signals more accurately, their parameter optimization is more involved (as discussed later).

Turning to the noise component, the noise vector $\mathbf{w}$ is assumed to follow the probability density function (PDF) 
\begin{equation}
    \mathbf{w}\sim p_\mathbf{w}(\mathbf{w};\boldsymbol\gamma)
    \label{equ:noise_distr}
\end{equation}
parameterized by an unknown vector $\boldsymbol\gamma$. 
Depending on the adopted noise model, $\boldsymbol\gamma$ captures essential statistical properties such as the background variance, coloration, or shape parameters governing non-Gaussian behavior.

\subsection{Formulation of the Detection Problem}
Having established a general parameterization for our problem, by combining \eqref{equ:data_model} and \eqref{equ:noise_distr}, the likelihood function can be written as
\begin{equation}
    p(\mathbf{x}|\boldsymbol{\zeta};\theta,\boldsymbol\eta,\boldsymbol\gamma)=p_\mathbf{w}(\mathbf{x}-\theta\mathbf{s}(\boldsymbol\eta,\boldsymbol\zeta);\boldsymbol\gamma).
    \label{equ:likelihood}
\end{equation}
The detection problem is formulated as a parametric hypothesis test, with the hypotheses defined as
\begin{align}
    &\mathcal{H}_0:\ \theta=0\ (\text{noise only})\\
    &\mathcal{H}_1:\ \theta>0\ (\text{signal present}).
    \label{equ:hypothesis}
\end{align}
If all parameters were known a priori, the optimal detector in the Neyman--Pearson sense \cite{lehmann2005testing} would be the likelihood ratio test. However, the true values of $\theta$, $\boldsymbol\eta$, $\boldsymbol\zeta$, and $\boldsymbol\gamma$ are unknown in practice, necessitating a composite hypothesis testing framework to systematically eliminate the unknown variables.

Consistent with foundational statistical detection theory \cite{Kay1998Detection}, we apply distinct strategies for the different classes of parameters.
First, we marginalize with respect to the random vector $\boldsymbol\zeta$ to obtain the unconditional likelihood
\begin{equation}
    p(\mathbf{x};\theta,\boldsymbol\eta,\boldsymbol\gamma)=\mathbb{E}_{\boldsymbol\zeta}\{p_\mathbf{w}(\mathbf{x}-\theta\mathbf{s}(\boldsymbol\eta,\boldsymbol\zeta);\boldsymbol\gamma)\}.
    \label{equ:marg_likelihood}
\end{equation}
Second, to address the unknown deterministic parameters, the standard approach is the GLRT, which replaces unknown parameters with their maximum likelihood estimates (MLEs). However, because deriving a closed-form MLE for the signal strength $\theta$ (and for the scaling parameters of the linear and bilinear model) is mathematically elusive for generalized non-Gaussian distributions and random signals, we bypass this by employing a local expansion of the likelihood ratio around $\theta=0$.
For a fixed $\boldsymbol\eta$, this yields the seminal LO test statistic \cite{song2002advanced}
\begin{equation}
    T_{\text{LO}}(\boldsymbol\eta,\boldsymbol\gamma):=\frac{1}{p_\mathbf{w}(\mathbf{x};\boldsymbol\gamma)}\frac{\partial^\nu p(\mathbf{x};\theta,\boldsymbol\eta,\boldsymbol\gamma)}{\partial\theta^\nu}\bigg|_{\theta=0},
    \label{equ:LO}
\end{equation}
which is optimal in the low SNR regime (given $\boldsymbol\eta$ and $\boldsymbol\gamma$). 
Here, $\nu$ represents the smallest positive integer for which $T_{\text{LO}}(\boldsymbol\eta,\boldsymbol\gamma)$ evaluates to a non-zero value. 
Because the fault signal is modeled as a zero-mean stochastic process ($\mathbb{E}_{\boldsymbol{\zeta}}\{\mathbf{s}\}=\mathbf{0}$), the first derivative ($\nu=1$) is zero and the test evaluates the second derivative ($\nu=2$), indicating that the detector operates on the signal's covariance rather than its mean.

Third, we address the remaining deterministic fault parameters $\boldsymbol\eta$, which exist exclusively under the alternative hypothesis $\mathcal{H}_1$, by combining the LO test with the maximization principle of the GLRT, a framework formally established by Davies \cite{davies1977hypothesis,davies1987hypothesis}.
A prerequisite for Davies' maximization is that the test statistic must be properly normalized such that it is invariant to scaling the signal, as the signal scale should be solely determined by $\theta$. 
We therefore define the normalized LO statistic as
\begin{equation}
    \overline{T}_{\text{LO}}(\boldsymbol\eta,\boldsymbol\gamma):=\frac{T_{\text{LO}}(\boldsymbol\eta,\boldsymbol\gamma)}{\sqrt{\text{var}\{T_{\text{LO}}(\boldsymbol\eta,\boldsymbol\gamma)|\mathcal{H}_0\}}}.
    \label{equ:normLO}
\end{equation}
This way, subsequent maximization over $\boldsymbol\eta$ optimizes for structural alignment \cite{Ramirez2023} with the signal model rather than sheer scale, guaranteeing the validity of the Taylor series expansion on which the LO test statistic is based.
Finally, the noise parameters $\boldsymbol\gamma$ are replaced by their MLEs $\hat{\boldsymbol\gamma}$ obtained under the $\mathcal{H}_0$ assumption, a standard and theoretically justified practice in local hypothesis testing \cite{Kay1998Detection}.
Taking the maximum over the nuisance parameter space $\boldsymbol\eta$ yields the compact GLO test statistic
\begin{equation}
    T_{\text{GLO}}:=\underset{\boldsymbol{\eta}}{\max}\ \overline{T}_{\text{LO}}(\boldsymbol\eta,\hat{\boldsymbol\gamma}).
    \label{equ:GLO}
\end{equation}

\subsection{Mathematical Derivation}
We now evaluate the LO statistic for the data model described in Section~\ref{subsec:datamodel}. 
Inserting the marginalized likelihood \eqref{equ:marg_likelihood} into the LO definition \eqref{equ:LO}, and assuming standard regularity conditions that allow the interchange of differentiation and expectation, we obtain
\begin{equation}
    T_{\text{LO}}(\boldsymbol\eta,\boldsymbol\gamma)=\frac{1}{p_\mathbf{w}(\mathbf{x};\boldsymbol\gamma)}\mathbb{E}_{\boldsymbol\zeta}\left\{\frac{\partial^\nu p_\mathbf{w}(\mathbf{x}-\theta\mathbf{s}(\boldsymbol\eta,\boldsymbol\zeta);\boldsymbol\gamma)}{\partial\theta^\nu}\bigg|_{\theta=0}\right\}.
\end{equation}
Applying the multivariate chain rule for the first derivative ($\nu=1$) yields $-\mathbb{E}_{\boldsymbol\zeta}\{\mathbf{s}^T\}\nabla_{\mathbf{x}}p_\mathbf{w}(\mathbf{x};\boldsymbol\gamma)$, where the nabla operator $\nabla_{\mathbf{x}}$ is a column vector. 
Because the fault signal is zero-mean ($\mathbb{E}_{\boldsymbol\zeta}\{\mathbf{s}\}=\mathbf{0}$), this expression evaluates to zero, confirming that $\nu=2$ is required.

Applying the chain rule a second time for $\nu=2$ yields the quadratic form $\mathbf{s}^T\nabla_{\mathbf{x}}\nabla_{\mathbf{x}}^Tp_\mathbf{w}(\mathbf{x};\boldsymbol\gamma)\mathbf{s}$. 
Because a scalar is equal to its own trace, we can apply the cyclic property of the trace operator to move the expectation entirely onto the signal vector, yielding $\mathbb{E}_{\boldsymbol\zeta}\{\mathbf{s}\mathbf{s}^T\}=\mathbf{C}_{\mathbf{s}}(\boldsymbol\eta)$. 
The test statistic then becomes
\begin{equation}
    T_{\text{LO}}(\boldsymbol\eta,\boldsymbol\gamma)=\text{tr}\left\{\frac{\nabla_{\mathbf{x}}\nabla_{\mathbf{x}}^Tp_\mathbf{w}(\mathbf{x};\boldsymbol\gamma)}{p_\mathbf{w}(\mathbf{x};\boldsymbol\gamma)}\mathbf{C}_\mathbf{s}(\boldsymbol\eta)\right\},
    \label{equ:LOtrace}
\end{equation}
where $\nabla_{\mathbf{x}}\nabla_{\mathbf{x}}^T$ denotes the Hessian operator with respect to the measurement vector.

To express this normalized Hessian in a more conventional and numerically stable form, we relate it to the log-likelihood function. 
Let us define the score function as the gradient of the negative log-likelihood as
\begin{equation}
    \mathbf{g}(\mathbf{x};\boldsymbol\gamma)=-\nabla_{\mathbf{x}}\log p_\mathbf{w}(\mathbf{x};\boldsymbol\gamma),
    \label{equ:score}
\end{equation}
and the observed Fisher information (FI) matrix \cite{Kay2020Information} as
\begin{equation}
    \boldsymbol{\mathcal{F}}(\mathbf{x};\boldsymbol\gamma):=-\nabla_{\mathbf{x}}\nabla_{\mathbf{x}}^T\log p_\mathbf{w}(\mathbf{x};\boldsymbol\gamma),
    \label{equ:ofi}
\end{equation}
Applying standard derivative identities for the logarithm, \eqref{equ:LOtrace} can be written as 
\begin{equation}
    T_{\text{LO}}=\text{tr}\left\{\left(\mathbf{g}\mathbf{g}^T-\boldsymbol{\mathcal{F}}\right)\mathbf{C}_\mathbf{s}\right\},
\end{equation}
where explicit parameter dependencies have been dropped for notational brevity. We can simplify this expression further by inserting the covariance decomposition \eqref{equ:cov_decomp} and using the cyclic property of the trace, yielding
\begin{equation}
    T_{\text{LO}}=\text{tr}\left\{\mathbf{H}^T\left(\mathbf{g}\mathbf{g}^T-\boldsymbol{\mathcal{F}}\right)\mathbf{H}\mathbf{D}\right\}.
\end{equation}

Because $\mathbf{D}$ is a diagonal matrix, this trace can be expressed as an inner product 
\begin{equation}
    T_{\text{LO}}=\mathbf{y}^T\mathbf{d},
    \label{equ:LO_result}
\end{equation}
where $\mathbf{d}$ is the main diagonal vector of $\mathbf{D}$, and $\mathbf{y}$ is defined as
\begin{equation}
    \mathbf{y}=\text{diag}\left\{\mathbf{H}^T\left(\mathbf{g}\mathbf{g}^T-\boldsymbol{\mathcal{F}}\right)\mathbf{H}\right\}.
    \label{equ:y}
\end{equation}
Here, $\mathbf{y}$ can be interpreted intuitively as a generalized data envelope (as opposed to the parameterized signal envelope $\mathbf{d}$ that we are trying to estimate).
It is quadratic in the score function $\mathbf{g}$, projected onto the structural response matrix $\mathbf{H}$, and zero-meaned via the subtraction of the observed Fisher information $\boldsymbol{\mathcal{F}}$. 
The LO test statistic \eqref{equ:LO_result} can thus be interpreted as a simple inner product of the data envelope $\mathbf{y}$ and the signal envelope $\mathbf{d}$.

Moving to the normalized LO test statistic \eqref{equ:normLO}, we first establish that $\mathbb{E}_{\mathbf{x}}\left\{\mathbf{y}\right\}=\mathbf{0}$. 
This follows from classical estimation theory \cite{Kay1993Estimation}, as the expected outer product of the score function $\mathbb{E}_{\mathbf{x}}\{\mathbf{g}\mathbf{g}^T\}$ and the expected value of the observed Fisher information $\mathbb{E}_{\mathbf{x}}\{\boldsymbol{\mathcal{F}}\}$ both equate to the Fisher information matrix. 
Consequently, the covariance matrix of $\mathbf{y}$ is given by its second moment, $\mathbf{C}_\mathbf{y}:=\mathbb{E}_\mathbf{x}\left\{\mathbf{y}\mathbf{y}^T\right\}$ and the variance of the LO test statistic is $\text{var}\{T_{\text{LO}}\}=\mathbf{d}^T\mathbf{C}_\mathbf{y}\mathbf{d}$.
Dividing by the standard deviation yields the normalized test statistic
\begin{equation}
    \overline{T}_{\text{LO}}(\boldsymbol\eta,\boldsymbol\gamma)=\frac{\mathbf{y}^T\mathbf{d}}{\sqrt{\mathbf{d}^T\mathbf{C}_\mathbf{y}\mathbf{d}}}.
    \label{equ:norm_statistic_cov}
\end{equation}
To pave the way for efficient maximization in \eqref{equ:GLO}, we define the quantities $\Tilde{\mathbf{d}}:=\mathbf{C}_\mathbf{y}^{1/2}\mathbf{d}$ and $\Tilde{\mathbf{y}}:=\mathbf{C}_\mathbf{y}^{-1/2}\mathbf{y}$, which allows us to rewrite \eqref{equ:norm_statistic_cov} as
\begin{equation}
    \overline{T}_{\text{LO}}(\boldsymbol\eta,\boldsymbol\gamma)=\frac{\Tilde{\mathbf{y}}^T\Tilde{\mathbf{d}}}{\|\Tilde{\mathbf{d}}\|_2}.
    \label{equ:norm_statistic_prew}
\end{equation}
Finally, inserting \eqref{equ:norm_statistic_prew} into the GLO statistic \eqref{equ:GLO}, we get
\begin{equation}
    T_{\text{GLO}}=\underset{\boldsymbol\eta}{\max}\ \frac{\Tilde{\mathbf{y}}^T\Tilde{\mathbf{d}}}{\|\Tilde{\mathbf{d}}\|_2}\hspace{0.5cm}\text{s.t.}\hspace{0.5cm}\mathbf{d}\geq\mathbf{0},
    \label{equ:GLO_general_result}
\end{equation}
where $\mathbf{y}$ is evaluated at $\hat{\boldsymbol\gamma}$, and the non-negativity constraint ensures that the covariance matrix $\mathbf{C}_\mathbf{s}$ remains positive semidefinite.

Alternatively, as the optimization problem \eqref{equ:GLO_general_result} is scale-invariant with respect to $\Tilde{\mathbf{d}}$, finding the argument that maximizes this normalized inner product is equivalent to finding the argument that minimizes the Euclidean distance $\|\Tilde{\mathbf{y}}-\Tilde{\mathbf{d}}\|_2^2$, as detailed in Appendix~\ref{app:ls_equivalence}.
This allows us to employ well-established algorithms for optimization.

\subsection{Practical Noise Assumptions}\label{subsec:practical_noise}
Having derived a general expression for the GLO in \eqref{equ:GLO_general_result}, we now compute the generalized data envelope $\mathbf{y}$ under practical noise assumptions.
Note, however, that \eqref{equ:GLO_general_result} and \eqref{equ:y} are general expressions that are not restricted to the noise model discussed in the following.

Vibration measurements are typically heavily correlated, necessitating a colored noise model for $p_\mathbf{w}(\mathbf{w})$. 
Although the noise power spectral density might be considered locally white within the bandwidth $B$ of the impulse response $h[n]$, the carrier frequency $f_\mathrm{c}$ is assumed unknown a priori. 
Consequently, the detection algorithm must operate over a broad frequency range, making the modeling of noise coloration essential.

Furthermore, industrial vibration data frequently contains impulsive outliers, invalidating the standard Gaussian noise assumption. 
To maintain mathematical simplicity while jointly addressing coloration and non-Gaussianity, we model the noise $\mathbf{w}$ as a stationary autoregressive (AR) process of order $m$, driven by a standardized (unit-scale), independent and identically distributed (IID), non-Gaussian noise sequence $z[n]$. 
This can be written as
\begin{equation}
    w[n]=-\sum\limits_{k=1}^ma_kw[n-k]+\sigma z[n],
    \label{equ:noise_AR}
\end{equation}
where $a_k$ are the AR filter coefficients and $\sigma$ is an unknown noise scale parameter. 
The nuisance parameters of the noise are grouped as $\boldsymbol\gamma:=[\sigma,a_1,a_2,\dots,a_m]^T$.
Defining $a_0=1$, \eqref{equ:noise_AR} can be written as a whitening operation
\begin{equation}
    z[n]=\frac{1}{\sigma}\sum\limits_{k=0}^{m}a_kw[n-k]=\sum\limits_{k=0}^{m}a[k]w[n-k],
    \label{equ:whitening}
\end{equation}
where $a[k]:=a_k/\sigma$.
Transitioning to vector notation, we get $\mathbf{z}=\mathbf{A}\mathbf{w}\in\mathbb{R}^N$, where $\mathbf{A}\in\mathbb{R}^{N\times N}$ is a lower-triangular Toeplitz matrix with $1/\sigma$ on the main diagonal and $a[k]$ on the subsequent subdiagonals.

Because $\text{det}\{\mathbf{A}\}=\sigma^{-N}$, the PDF of the colored noise maps from the driving noise PDF as
\begin{equation}
    p_\mathbf{w}(\mathbf{w})=\sigma^{-N}p_\mathbf{z}(\mathbf{A}\mathbf{w})=\sigma^{-N}\prod\limits_{n=0}^{N-1}p_z([\mathbf{A}\mathbf{w}]_n),
\end{equation}
which allows us to easily evaluate the score function vector required for the GLO statistic. 
Let us define the scalar score function of the non-Gaussian driving noise as
\begin{equation}
    \phi(z[n]):=-\frac{\partial}{\partial z[n]}\log p_z(z[n]),
    \label{equ:scalar_score}
\end{equation}
and let $\boldsymbol{\phi}(\mathbf{z})$ denote its element-wise application to a vector. 
Applying the chain rule, the score vector \eqref{equ:score} for the correlated measurement $\mathbf{x}$ (evaluated under the $\mathcal{H}_0$ assumption where $\mathbf{x}=\mathbf{w}$) becomes
\begin{equation}
    \mathbf{g}(\mathbf{x})=-\nabla_\mathbf{x}\log p_\mathbf{w}(\mathbf{x})=\mathbf{A}^T\boldsymbol{\phi}(\mathbf{A}\mathbf{x}).
    \label{equ:score_AR}
\end{equation}

When the underlying driving noise $z[n]$ follows a heavy-tailed non-Gaussian distribution, its scalar score function $\phi(z[n])$ naturally takes the shape of a limiter. 
Consequently, the term $\boldsymbol{\phi}(\mathbf{A}\mathbf{x})$ acts as a robustification step, whitening the data and limiting the influence of impulsive outliers.
The subsequent multiplication with $\mathbf{A}^T$ acts as an anti-causal filter operation, mimicking forward-backward filtering that cancels changes in phase introduced by the initial causal filtering operation $\mathbf{A}\mathbf{x}$.

The observed FI \eqref{equ:ofi} is given by
\begin{equation}
    \boldsymbol{\mathcal{F}}(\mathbf{x})=-\nabla_\mathbf{x}\nabla_\mathbf{x}^T\log p_\mathbf{w}(\mathbf{x})=\mathbf{A}^T\text{diag}\{\boldsymbol{\phi}'(\mathbf{A}\mathbf{x})\}\mathbf{A},
    \label{equ:ofi_AR}
\end{equation}
where 
\begin{equation}
    \phi'(z[n]):=-\frac{\partial^2}{\partial z[n]^2}\log p_z(z[n]),
    \label{equ:scalar_ofi}
\end{equation}
and $\text{diag}\{\boldsymbol{\phi}'(\mathbf{z})\}$ denotes a diagonal matrix whose main diagonal contains the element-wise application of $\phi'(z[n])$ to the vector $\mathbf{z}$.

To capture the impulsive nature of background noise in industrial vibration data, we require a distribution with heavier tails than the Gaussian, ensuring robustness to outliers. 
Furthermore, utilizing a distribution with a monotonically non-decreasing score function avoids the redescending behavior encountered with certain heavy-tailed models. 
This guarantees that the score-based test statistic remains responsive at higher SNRs \cite{zoubir2018robust}, a critical property for detecting inherently impulsive bearing fault signatures. 
To satisfy these criteria, the noise $z[n]$ is modeled here as a logistic distribution, defined as $p_z(z[n]) = \frac{1}{4}\operatorname{sech}^2\left(\frac{z[n]}{2}\right)$. 
Consequently, the memoryless nonlinearities required for extracting the generalized data envelope evaluate to
\begin{equation}
    \phi(z[n]) = \tanh\left(\frac{z[n]}{2}\right),
    \label{equ:score_logistic}
\end{equation}
and
\begin{equation}
    \phi'(z[n]) =  \frac{1}{2} \operatorname{sech}^2\left(\frac{z[n]}{2}\right).
    \label{equ:ofi_logistic}
\end{equation}

\subsection{Generalized Envelope Extraction}\label{subsec:generalized_envelope}
Under the practical noise assumptions introduced above, the evaluation of $\mathbf{y}$ can be significantly simplified.
Combining \eqref{equ:y} with \eqref{equ:score_AR} and \eqref{equ:ofi_AR}, we get
\begin{equation}
    \mathbf{y}=\text{diag}\left\{\mathbf{H}^T\mathbf{A}^T\left(\boldsymbol{\phi}(\mathbf{z})\boldsymbol{\phi}(\mathbf{z})^T-\text{diag}\{\boldsymbol{\phi}'(\mathbf{z})\}\right)\mathbf{A}\mathbf{H}\right\},
    \label{equ:data_envelope_inserted}
\end{equation}
where $\mathbf{z}=\mathbf{A}\mathbf{x}$, or in sequence notation $z[n]=a[n]\,\ast\, x[n]$.
We can define a combined bandpass filter $u[n]=h[n]\ast a[n]$, written in matrix notation as $\mathbf{U}=\mathbf{A}\mathbf{H}$.
Crucially, we have not yet explicitly modeled the original bandpass impulse response $h[n]$, except for parameterizing it by the bandwidth parameter $B$ and the center frequency $f_\mathrm{c}$.
Depending on the measurement setup, the AR filter shaping the noise $z[n]$ will likely also act on the fault signal itself, as they typically propagate through the same environment.
Because the AR filter acting on $h[n]$ and the prewhitening filter $a[n]$ effectively cancel each other out, we can model the combined filter as 
\begin{equation}
    u[n]=\frac{1}{\sigma}\exp(-\pi Bn)\cos(2\pi f_\mathrm{c}n),\quad n\geq0, 
\end{equation}
It is important to note that selecting the appropriate signal and noise coloration models is crucial and must be tailored to the specific application. 
For instance, in the presence of electromagnetic interference that does not share a signal path with the fault signal, the noise model must be adjusted accordingly.

Let us separate \eqref{equ:data_envelope_inserted} into two terms. 
The first component $\mathrm{diag}\{(\mathbf{U}^T\boldsymbol\phi(\mathbf{z}))(\mathbf{U}^T\boldsymbol\phi(\mathbf{z}))^T\}$ reduces in sequence notation to the element-wise square of the score-transformed data correlated with the fault response, $\left(\phi(z[n])\ast u[-n]\right)^2$.
The second component $\mathrm{diag}\{\mathbf{U}^T\text{diag}\{\boldsymbol{\phi}'(\mathbf{z})\}\mathbf{U}\}$ can be shown to reduce to a correlation of the observed FI-transformed data $\phi'(z[n])$ with the element-wise squared fault response, yielding $\phi'(z[n])\ast\left(u[-n]\right)^2$.
Combining the two terms, we get
\begin{equation}
    y[n]= \left(\phi(z[n])\ast u[-n]\right)^2-\left(\phi'(z[n]) \ast (u[-n])^2 \right).
    \label{equ:gen_data_env_sequence}
\end{equation}
Thus, we only require convolutions and memoryless transformations, and circumvent operations involving $N\times N$ matrices.

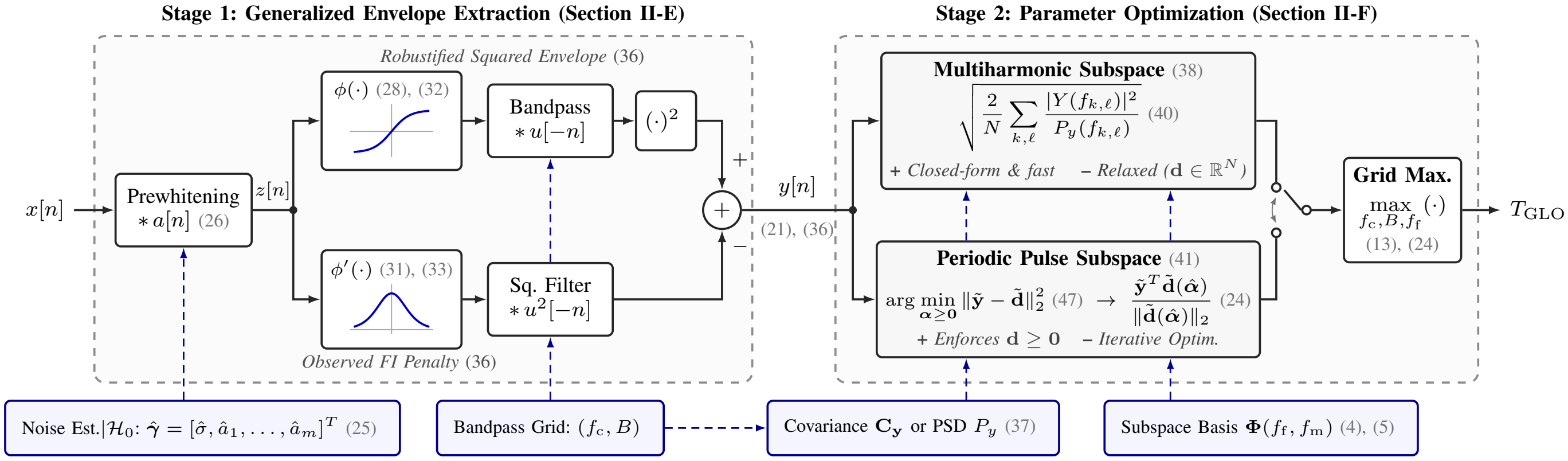
\begin{figure*}[!t]
\centering
\resizebox{\textwidth}{!}{%
\begin{tikzpicture}[
    font=\footnotesize,
    % Proportioned IEEE arrowhead sizes that never crowd short segments
    line/.style={draw=black!85, thick, -{Latex[length=4.5pt, width=3.2pt]}},
    paramline/.style={draw=blue!55!black, semithick, densely dashed, -{Latex[length=4.0pt, width=2.8pt]}},
    eqref/.style={font=\scriptsize, text=black!55},
    % Standard DSP blocks
    block/.style={
        draw=black!85, 
        thick, 
        rectangle, 
        rounded corners=2pt, 
        fill=white, 
        minimum height=0.96cm, 
        minimum width=1.65cm, 
        align=center
    },
    % Nonlinearity blocks with Kay-style inset plots
    nlblock/.style={
        draw=black!85, 
        thick, 
        rectangle, 
        rounded corners=2pt, 
        fill=white, 
        minimum height=1.30cm, 
        minimum width=1.85cm
    },
    % Stage 2 subspace optimization blocks
    optblock/.style={
        draw=black!85, 
        thick, 
        rectangle, 
        rounded corners=2pt, 
        fill=gray!6, 
        minimum height=1.52cm, 
        minimum width=4.90cm, 
        align=center
    },
    % Summation junction
    sum/.style={
        draw=black!85, 
        thick, 
        circle, 
        fill=white, 
        minimum size=0.50cm, 
        inner sep=0pt
    },
    % Switch terminals
    term/.style={
        draw=black!85,
        thick,
        circle,
        fill=white,
        minimum size=3.2pt,
        inner sep=0pt
    },
    % Dashed stage containers
    stagebox/.style={
        draw=black!45, 
        dashed, 
        thick, 
        rounded corners=4pt, 
        fill=gray!3
    },
    % Bottom nuisance parameter / model boxes
    parambox/.style={
        draw=blue!55!black, 
        thick, 
        rectangle, 
        rounded corners=2pt, 
        fill=blue!4, 
        minimum height=0.72cm, 
        inner xsep=0.22cm,
        align=center,
        font=\scriptsize
    }
]

% ==================== STAGE 1: ENVELOPE EXTRACTION ====================
% Input & Prewhitening (y = 0)
\node[anchor=east] (x) at (0.35, 0) {$x[n]$};
\node[block, minimum width=1.80cm] (ar) at (1.80, 0) {
    Prewhitening\\$*\, a[n]$ {\color{black!55}\scriptsize\eqref{equ:whitening}}
};
\coordinate (split1) at (3.25, 0);

% --- Top Branch (y = +1.18): Robustified Squared Envelope ---
\node[nlblock] (phi) at (4.55, 1.18) {};
% Inset axes & Logistic Score limiter curve: \phi(z) = \tanh(z/2)
\draw[thin, gray!70] ([xshift=-0.55cm, yshift=-0.14cm]phi.center) -- ([xshift=0.55cm, yshift=-0.14cm]phi.center);
\draw[thin, gray!70] ([xshift=0cm, yshift=-0.48cm]phi.center) -- ([xshift=0cm, yshift=0.22cm]phi.center);
\draw[thick, blue!75!black, smooth, samples=25, domain=-0.50:0.50] 
    plot (\x + 4.55, {1.18 - 0.14 + 0.28*tanh(4.2*\x)});
\node[font=\scriptsize, anchor=north] at ([yshift=-0.02cm]phi.north) {$\phi(\cdot)$ {\color{black!55}\eqref{equ:scalar_score}, \eqref{equ:score_logistic}}};

\node[block] (u1) at (6.65, 1.18) {
    Bandpass\\$*\, u[-n]$
};
\node[block, minimum width=0.78cm, minimum height=0.78cm] (sq) at (8.18, 1.18) {
    $(\cdot)^2$
};

% --- Bottom Branch (y = -1.18): Observed FI Penalty ---
\node[nlblock] (phip) at (4.55, -1.18) {};
% Inset axes & Logistic Observed FI curve: \phi'(z) = 0.5*sech^2(z/2)
\draw[thin, gray!70] ([xshift=-0.55cm, yshift=-0.40cm]phip.center) -- ([xshift=0.55cm, yshift=-0.40cm]phip.center);
\draw[thin, gray!70] ([xshift=0cm, yshift=-0.46cm]phip.center) -- ([xshift=0cm, yshift=0.20cm]phip.center);
\draw[thick, blue!75!black, smooth, samples=25, domain=-0.50:0.50] 
    plot (\x + 4.55, {-1.18 - 0.40 + 0.48/(cosh(3.9*\x)^2)});
\node[font=\scriptsize, anchor=north] at ([yshift=-0.02cm]phip.north) {$\phi'(\cdot)$ {\color{black!55}\eqref{equ:scalar_ofi}, \eqref{equ:ofi_logistic}}};

\node[block] (u2) at (6.65, -1.18) {
    Sq.\ Filter\\$*\, u^2[-n]$
};

% --- Summation Node (y = 0) ---
\node[sum] (sum) at (8.92, 0) {$+$};

% --- Branch Annotations ---
\node[font=\scriptsize\itshape, text=black!70] at (6.15, 2.02) {Robustified Squared Envelope \eqref{equ:gen_data_env_sequence}};
\node[font=\scriptsize\itshape, text=black!70] at (4.65, -2.02) {Observed FI Penalty \eqref{equ:gen_data_env_sequence}};

% --- Stage 1 Signal Connections ---
\draw[line] (x.east) -- (ar.west);
\draw[thick, draw=black!85] (ar.east) -- node[above, font=\scriptsize] {$z[n]$} (split1);
\fill[black!85] (split1) circle (1.5pt);
\draw[line] (split1) |- (phi.west);
\draw[line] (split1) |- (phip.west);
\draw[line] (phi.east) -- (u1.west);
\draw[line] (u1.east) -- (sq.west);
\draw[line] (phip.east) -- (u2.west);
\draw[line] (sq.east) -| node[pos=0.78, right, font=\scriptsize] {$+$} (sum.north);
\draw[line] (u2.east) -| node[pos=0.88, right, font=\scriptsize] {$-$} (sum.south);

% ==================== STAGE 2: PARAMETER OPTIMIZATION ====================
\coordinate (split2) at (10.65, 0);

% Top Optimization Path: Multiharmonic Subspace
\node[optblock] (mh) at (13.50, 1.18) {
    \textbf{Multiharmonic Subspace} {\color{black!55}\scriptsize\eqref{equ:multiharmonic_basis}}\\[1pt]
    {\scriptsize $\displaystyle\sqrt{\frac{2}{N}\sum_{k,\ell} \frac{|Y(f_{k,\ell})|^2}{P_y(f_{k,\ell})}}$ {\color{black!55}\eqref{equ:GLO_multiharmonic}}}\\[3pt]
    {\scriptsize\color{black!75}\textbf{+}~\textit{Closed-form \& fast}\hspace{0.35cm}\textbf{--}~\textit{Relaxed ($\mathbf{d}\in\mathbb{R}^N$)}}
};

% Bottom Optimization Path: Periodic Pulse Subspace
\node[optblock] (pt) at (13.50, -1.18) {
    \textbf{Periodic Pulse Subspace} {\color{black!55}\scriptsize\eqref{equ:pulse_train_basis}}\\[2pt]
    {\scriptsize $\displaystyle\arg\min_{\boldsymbol{\alpha} \ge \mathbf{0}} \|\tilde{\mathbf{y}} - \tilde{\mathbf{d}}\|_2^2$ {\color{black!55}\eqref{equ:LS_formulation}} $\;\rightarrow\; \displaystyle\frac{\tilde{\mathbf{y}}^T\tilde{\mathbf{d}}(\hat{\boldsymbol{\alpha}})}{\|\tilde{\mathbf{d}}(\hat{\boldsymbol{\alpha}})\|_2}$ {\color{black!55}\eqref{equ:GLO_general_result}}}\\[2pt]
    {\scriptsize\color{black!75}\textbf{+}~\textit{Enforces $\mathbf{d}\ge\mathbf{0}$}\hspace{0.30cm}\textbf{--}~\textit{Iterative Optim.}}
};

% IEEE SPDT Selector Switch between alternative subspace models
\node[term] (sw_top) at (16.25, 0.30) {};
\node[term] (sw_bot) at (16.25, -0.30) {};
\node[term] (sw_out) at (16.65, 0.00) {};
\draw[thick, black!85] (sw_out.west) -- ([xshift=1pt, yshift=-1pt]sw_top.east);
\draw[thin, black!55, {Latex[length=3.0pt, width=2.2pt]}-{Latex[length=3.0pt, width=2.2pt]}, bend right=25] 
    ([yshift=-1.5pt]sw_top.south) to ([yshift=1.5pt]sw_bot.north);

% Grid Maximization Block (shortened input arrow, well-aligned output arrow)
\node[block, minimum width=1.55cm, minimum height=1.38cm] (max) at (17.92, 0) {
    \textbf{Grid Max.}\\[2pt]
    $\displaystyle\max_{f_{\mathrm{c}}, B, f_{\mathrm{f}}} (\cdot)$\\[2pt]
    {\color{black!55}\scriptsize\eqref{equ:GLO}, \eqref{equ:GLO_general_result}}
};

% Final Output (west-anchored for exact arrow shaft length)
\node[anchor=west] (tglo) at (19.22, 0) {$T_{\mathrm{GLO}}$};

% --- Stage 2 Signal Connections ---
% Generous 1.48 cm span for y[n] centered in the inter-stage gap
\draw[thick, draw=black!85] (sum.east) -- 
    node[above=1pt, font=\footnotesize] {$y[n]$} 
    node[below=1pt, eqref] {\eqref{equ:y}, \eqref{equ:gen_data_env_sequence}} (split2);
\fill[black!85] (split2) circle (1.5pt);
\draw[line] (split2) |- (mh.west);
\draw[line] (split2) |- (pt.west);
\draw[thick, draw=black!85] (mh.east) -| (sw_top.north);
\draw[thick, draw=black!85] (pt.east) -| (sw_bot.south);
\draw[line] (sw_out.east) -- (max.west);
\draw[line] (max.east) -- (tglo.west);

% ==================== BACKGROUND STAGE CONTAINERS ====================
\begin{scope}[on background layer]
    \draw[stagebox] (0.62, -2.28) rectangle (9.32, 2.30);
    \node[font=\footnotesize\bfseries, anchor=south] at (4.97, 2.33) {Stage 1: Generalized Envelope Extraction (Section~\ref{subsec:generalized_envelope})};

    \draw[stagebox] (10.42, -2.28) rectangle (18.92, 2.30);
    \node[font=\footnotesize\bfseries, anchor=south] at (14.67, 2.33) {Stage 2: Parameter Optimization (Section~\ref{subsec:param_optim})};
\end{scope}

% ==================== BOTTOM PARAMETER BUS (y = -2.88) ====================
% 1. H0 Noise MLE
\node[parambox] (gamma) at (2.05, -2.88) {
    Noise Est.$|\mathcal{H}_0$: $\hat{\boldsymbol{\gamma}} = [\hat{\sigma}, \hat{a}_1, \dots, \hat{a}_m]^T$ {\color{black!55}\eqref{equ:noise_AR}}
};

% 2. Bandpass Grid
\node[parambox] (fcb) at (6.65, -2.88) {
    Bandpass Grid: $(f_{\mathrm{c}}, B)$
};

% 3. Analytical Covariance & PSD
\node[parambox] (cy) at (11.45, -2.88) {
    Covariance $\mathbf{C}_{\mathbf{y}}$ or PSD $P_y$ {\color{black!55}\eqref{equ:covy}}
};

% 4. Subspace Basis
\node[parambox] (ff) at (16.05, -2.88) {
    Subspace Basis $\mathbf{\Phi}(f_{\mathrm{f}}, f_{\mathrm{m}})$ {\color{black!55}\eqref{equ:diag_param_linear}, \eqref{equ:diag_param_bilinear}}
};

% --- Pure Vertical & Orthogonal Parameter Routing (Exact Node-Border Anchors) ---
% 1. Gamma -> Prewhitening
\draw[paramline] (ar.south |- gamma.north) -- (ar.south);

% 2. Bandpass Grid (f_c, B) -> u^2[-n] -> u[-n], and -> Covariance C_y
\draw[paramline] (fcb.north) -- (u2.south);
\draw[paramline] (u2.north) -- (u1.south);
\draw[paramline] (fcb.east) -- (cy.west);

% 3. Covariance C_y -> Periodic Pulse (pt) -> Multiharmonic (mh)
\draw[paramline] (12.15, 0 |- cy.north) -- (12.15, 0 |- pt.south);
\draw[paramline] (12.15, 0 |- pt.north) -- (12.15, 0 |- mh.south);

% 4. Subspace Basis \Phi -> Periodic Pulse (pt) -> Multiharmonic (mh)
\draw[paramline] (14.85, 0 |- ff.north) -- (14.85, 0 |- pt.south);
\draw[paramline] (14.85, 0 |- pt.north) -- (14.85, 0 |- mh.south);

\end{tikzpicture}%
}
\caption{Block diagram of the proposed GLO detector under the practical noise assumptions discussed in Section~\ref{subsec:practical_noise}. \textbf{Stage 1} extracts the generalized data envelope $y[n]$ \eqref{equ:gen_data_env_sequence} by prewhitening the measurements $x[n]$ \eqref{equ:whitening}, applying the memoryless score function $\phi(z[n])$ and observed Fisher information nonlinearity $\phi'(z[n])$, and filtering with $u[-n]$ and $u^2[-n]$. \textbf{Stage 2} carries out the maximization in \eqref{equ:GLO}, \eqref{equ:GLO_general_result} in two steps: first optimizing over the linear/bilinear envelope scaling parameters $\boldsymbol{\alpha}$ using either a multiharmonic subspace \eqref{equ:GLO_multiharmonic} or a non-negative periodic pulse subspace \eqref{equ:LS_formulation}, followed by maximizing the resulting statistic over the remaining grid parameters $(f_{\mathrm{f}}, f_{\mathrm{c}}, B)$.}
\label{fig:block_diagram}
\end{figure*}

The generalized envelope \eqref{equ:gen_data_env_sequence} shares great similarity with conventional envelope extraction procedures.
The first part can be interpreted as a squared envelope (prewhitening, bandpass filtering, and squaring) with the addition of score-transforming the data, which optimally accounts for outliers attributed to a heavy-tailed noise distribution in the weak signal regime.
The second part acts as a penalty term, zero-meaning (under $\mathcal{H}_0$) $y[n]$ by the correlated, observed FI-transformed data, which can be interpreted as a measure of confidence.
Stage 1 in Fig.~\ref{fig:block_diagram} shows an overview of the generalized envelope extraction process.

Finally, under the practical noise assumption considered here, the Toeplitz covariance matrix $\mathbf{C}_\mathbf{y}$ can be derived analytically, yielding
\begin{equation}
    [\mathbf{C}_\mathbf{y}]_{i,i+k}=2I^2(r_u[k])^2+(\kappa-2I^2)r_{u^2}[k],
    \label{equ:covy}
\end{equation}
where $r_u[k]$ is the autocorrelation sequence of $u[n]$, $r_{u^2}[k]$ is the autocorrelation sequence of $(u[n])^2$, $I=\mathbb{E}\{\phi(z[n])^2\}$, and $\kappa =\mathbb{E}\{(\phi(z[n])^2-\phi'(z[n]))^2\}$.

\subsection{Parameter Optimization}\label{subsec:param_optim}
In the following we specify the envelope subspace matrices $\boldsymbol{\Phi}$ in \eqref{equ:diag_param_linear} or $\boldsymbol{\Phi}_\mathrm{f}$ and $\boldsymbol{\Phi}_\mathrm{m}$ in \eqref{equ:diag_param_bilinear}, associated with the temporal distribution of variance. 
We discuss two viable approaches: the multiharmonic subspace and the newly proposed shifted pulse train subspace. 

Most classical methods in the literature rely on harmonics in the envelope spectrum, which in our framework translates to using a multiharmonic basis \cite{Christensen2009Multi} (with additional sidebands for modulated faults \cite{mcfadden1984model}).
The multiharmonic subspace matrix is defined by its $n$th row as \cite{Kay2013Practical}
\begin{equation}
    [\boldsymbol{\Phi}]_n=\big[\cos(2\pi f_{k,\ell}n),\ \sin(2\pi f_{k,\ell}n)\big]_{k=1,\dots,K,\ \ell=-M,\dots,M},
    \label{equ:multiharmonic_basis}
\end{equation}
with the harmonic and sideband frequencies $f_{k,\ell}=kf_\mathrm{f}+\ell f_\mathrm{m}$, the model order $K$, and $M$ sidebands on each side of every harmonic ($M=0$ for unmodulated faults).
To arrive at the harmonic sum in the envelope spectrum the non-negativity constraint in \eqref{equ:GLO_general_result} has to be relaxed.
Inserting the closed-form solution for the unconstrained optimized scaling parameters $\hat{\boldsymbol\alpha}\propto(\Tilde{\boldsymbol{\Phi}}^T\Tilde{\boldsymbol{\Phi}})^{-1}\Tilde{\boldsymbol{\Phi}}^T\Tilde{\mathbf{y}}$, where $\Tilde{\boldsymbol{\Phi}}=\mathbf{C}_\mathbf{y}^{1/2}\boldsymbol{\Phi}$, back into the objective function yields \cite{Quinn1991Estimating,Guger2025asymptotic,Quinn2021Fast}
\begin{align}
    T_{\text{GLO}}&\approx\underset{f_\mathrm{f},f_\mathrm{c},B}{\max}\ \sqrt{\Tilde{\mathbf{y}}^T\Tilde{\boldsymbol{\Phi}}(\Tilde{\boldsymbol{\Phi}}^T\Tilde{\boldsymbol{\Phi}})^{-1}\Tilde{\boldsymbol{\Phi}}^T\Tilde{\mathbf{y}}}\\
    &\approx\underset{f_\mathrm{f},f_\mathrm{c},B}{\max}\ \sqrt{\frac{2}{N}\sum\limits_{k=1}^{K}\sum\limits_{\ell=-M}^{M}\frac{|Y(f_{k,\ell})|^2}{P_y(f_{k,\ell})}},
    \label{equ:GLO_multiharmonic}
\end{align}
where $Y(f)$ is the discrete-time Fourier transform of $y[n]$, and $P_y(f)$ is the power spectral density (PSD) of $y[n]$, i.e., the DTFT of $r_y[k]:=[\mathbf{C}_\mathbf{y}]_{i,i+k}$ in \eqref{equ:covy}. This holds for large $N$ and $f_{k,\ell}$ well separated from each other, $0$, and $1/2$.

Note that besides restricting the model order $K$, \eqref{equ:GLO_multiharmonic} does not capture the spectral decay of smooth pulse trains. 
Modeling the background PSD $P_y$ in isolation can degrade performance by erroneously overweighting high frequencies where noise drops.
While weighting harmonics by their local SNR is inherent to random models \cite{Kay1998Detection}, deterministic multiharmonic models require explicit regularization to achieve this \cite{guger2025enhancing,guger2026smooth}.

As an alternative to the multiharmonic model, we propose a basis of shifted periodic pulse trains. 
Let $s_\mathrm{p}[n]=\exp{(-n^2/(2\sigma_\mathrm{p}^2))}$ be a discrete Gaussian pulse and $\sigma_\mathrm{p}$ its width parameter. 
To model unknown pulse shapes and time shifts, we construct a basis of $K'=\lfloor P/\sigma_\mathrm{p}\rfloor$ shifted pulse trains. We define the $k$th basis vector as $v_k[n]=\sum_{m=-\infty}^{\infty}s_\mathrm{p}[n-k(P/K')-mP]$, ensuring uniform shifting across the period $P$. The pulse width $\sigma_\mathrm{p}$ is chosen sufficiently narrow to represent the expected low-pass pulse via superposition. 
The periodic pulse subspace matrix $\boldsymbol{\Phi}$ (and similarly $\boldsymbol{\Phi}_\mathrm{f}$ and $\boldsymbol{\Phi}_\mathrm{m}$) is defined by its $n$th row as
\begin{equation}
    [\boldsymbol{\Phi}]_n=\begin{bmatrix}
        v_0[n] & v_1[n] & \hdots & v_{K'-1}[n]
    \end{bmatrix},
    \label{equ:pulse_train_basis}
\end{equation}
and the parameter vector $\boldsymbol\alpha$ contains the $K'$ scaling amplitudes. 
In practice, we subtract the time average of $\mathbf{y}$, so that the constant component of $\boldsymbol{\Phi}\boldsymbol\alpha$ ignores non-cyclic changes of the in-band energy.
Since all basis vectors are non-negative, the signal constraint $\mathbf{d}\geq\mathbf{0}$ in \eqref{equ:GLO_general_result} can be enforced by a parameter-space constraint $\boldsymbol\alpha\geq\mathbf{0}$ (or $\boldsymbol\alpha_\mathrm{f}, \boldsymbol\alpha_\mathrm{m}\geq\mathbf{0}$). 
This allows the iterative optimization procedure to operate efficiently entirely within the parameter domain.

For unmodulated faults, estimating the fault envelope requires solving the non-negative least squares (LS) problem for the scaling parameters $\boldsymbol\alpha$ equivalent to \eqref{equ:GLO_general_result}, see also Appendix~\ref{app:ls_equivalence}, for which we employ projected gradient descent (PGD) \cite{bertsekas1999nonlinear}.
The optimization alternates between a standard gradient descent step, minimizing the linear LS objective, and a non-linear projection step, where an element-wise ramp function $\max(0,x)$ forces the estimated scaling parameters onto the non-negative orthant. 
Given an appropriate step size, this procedure is guaranteed to converge to the optimal solution \cite{bubeck2015convex}.
To accelerate convergence, we extend PGD by a momentum term, resulting in the fast iterative shrinkage-thresholding algorithm (FISTA) \cite{beck2009fast,odonoghue2015adaptive}.
Details on the optimization procedure are given in Appendix~\ref{app:param_optim_unmodulated}.

For modulated faults (e.g., inner race defects with load zone variations), the scaling parameters $\boldsymbol{\alpha}_\mathrm{f}$ and $\boldsymbol{\alpha}_\mathrm{m}$ of the fault and modulation envelopes can be estimated by solving the bilinear non-negative LS problem equivalent to \eqref{equ:GLO_general_result}, see also Appendix~\ref{app:ls_equivalence}. 
Unfortunately, to the best of our knowledge, this exact optimization problem has not yet received attention in the literature.
Here, we combine the principle of PGD, a standard algorithm for solving non-negative LS problems, with an alternating LS scheme, a standard approach to solve bilinear LS problems \cite{bertsekas1999nonlinear,Ling2018self}. 
In this approach, we alternate between fixing one parameter vector (e.g., $\boldsymbol{\alpha}_\mathrm{m}$) and estimating the non-fixed variable ($\boldsymbol{\alpha}_\mathrm{f}$) using FISTA.
As the scale between the two vectors $\boldsymbol\alpha_\mathrm{f}$ and $\boldsymbol\alpha_\mathrm{m}$ is ambiguous, see \eqref{equ:diag_param_bilinear}, a normalization step is applied to one of them.
Note that because the joint problem is bi-convex (it is only convex when one parameter vector is fixed), convergence to a global optimum is not guaranteed.
Details on the optimization procedure can be found in Appendix~\ref{app:param_optim_modulated}.

%% file: case_study.tex
\subsection{Reference Methods}
In the following, we compare the proposed GLO detector against state-of-the-art methods based on multiple versions of the envelope spectrum, including the RCC \cite{borghesani2014relationship}, ICS2 \cite{borghesani2014relationship}, LCgram \cite{smith2019optimal}, and PESOgram \cite{chen2023product}. 
Because these reference algorithms are typically utilized as band selectors, we incorporate the optimization over the bandpass parameters and the cyclic fault frequency into their statistics to obtain an end-to-end detection statistic, following the framework established in \cite{smith2019optimal}.

The benchmark detectors rely on different envelope spectra used to process the bandpass signal $x_\mathrm{bp}[n]=z[n]\ast u(f_\mathrm{c},B)[-n]$ of the prewhitened data $z[n]$ and the analytical bandpass signal $x_{\mathrm{bp},a}[n]=x_\mathrm{bp}[n]+\mathrm{j}\mathrm{Hilbert}\{x_\mathrm{bp}[n]\}$ \cite{randall2011rolling}. 
The squared envelope spectrum (SES), log-envelope spectrum (LES), and envelope spectrum (ES) are defined respectively as
\begin{gather}
    \mathrm{SES}(f_\mathrm{c},B,f) := \left|\sum\limits_{n=0}^{N-1}x_\mathrm{bp}[n]^2\mathrm{e}^{-\mathrm{j}2\pi nf/f_\mathrm{s}}\right|\\
    \mathrm{LES}(f_\mathrm{c},B,f) := \left|\sum\limits_{n=0}^{N-1}
    \log(|x_{\mathrm{bp},a}[n]|)\mathrm{e}^{-\mathrm{j}2\pi nf/f_\mathrm{s}}\right|\\
    \mathrm{ES}(f_\mathrm{c},B,f):=\left|\sum\limits_{n=0}^{N-1}
    |x_{\mathrm{bp},a}[n]|\mathrm{e}^{-\mathrm{j}2\pi nf/f_\mathrm{s}}\right|
\end{gather}
and the product envelope spectrum (PES) is defined as $\mathrm{PES}:=\mathrm{SES}\cdot\mathrm{LES}\cdot\mathrm{ES}$. 
Using these base spectra, the four benchmark detectors are summarized in Table~\ref{tab:benchmarks}.
For modulated faults, the inner sum, i.e., the sidebands, is evaluated for $\ell\in\{-2,-1,0,1,2\}$, and for unmodulated faults it is omitted ($\ell=0$).
The outer, multiharmonic summation is evaluated for $k\in\{1,2,3,4,5\}$ for both cases.
\begin{table}[htbp]
\caption{Definitions of Benchmark Detection Statistics}
\label{tab:benchmarks}
\centering
\begin{tabular}{@{}ll@{}}
\toprule
\textbf{Benchmark} & \textbf{Objective Function:} $\underset{\{f_\mathrm{c},B\}}{\max}$ \\
\midrule
RCC &
$\displaystyle \frac{\sum\limits_{\{k,\ell,f_\mathrm{f}\}}\mathrm{SES}^2\big(kf_\mathrm{f}+\ell f_\mathrm{m}\big)}{\mathrm{SES}^2\big(0\big)}$ \\ \addlinespace[0.4cm]
ICS2 &
$\displaystyle \frac{\sum\limits_{\{k\}}\max\limits_{\{f_\mathrm{f}\}} \sum\limits_{\{\ell\}}\mathrm{SES}^2\big(kf_\mathrm{f}+\ell f_\mathrm{m}\big)}{\mathrm{SES}^2\big(0\big)}$ \\ \addlinespace[0.4cm]
LCgram &
$\displaystyle \sum\limits_{\{k\}}\max\limits_{\{f_\mathrm{f}\}} \sum\limits_{\{\ell\}}\mathrm{LES}^2\big(kf_\mathrm{f}+\ell f_\mathrm{m}\big)$ \\ \addlinespace[0.4cm]
PESOgram &
$\displaystyle \frac{\sum\limits_{\{k\}}\max\limits_{\{f_\mathrm{f}\}} \sum\limits_{\{\ell\}}\mathrm{PES}\big(kf_\mathrm{f}+\ell f_\mathrm{m}\big)}{\sum\limits_{f} \mathrm{PES}\big(f\big) - \sum\limits_{\{k\}}\max\limits_{\{f_\mathrm{f}\}} \sum\limits_{\{\ell\}}\mathrm{PES}\big(kf_\mathrm{f}+\ell f_\mathrm{m}\big)}$ \\
\bottomrule
\end{tabular}
\end{table}
\subsection{Simulated Data}
To evaluate performance under controlled conditions, we conduct a simulation study.
Recall the assumption that the fault signal and the additive noise propagate through the same environment and share the same coloration.
We therefore generate the data by convolving the ``uncolored'' impulse response $u[n]=\exp(-\pi Bn/f_\mathrm{s})\cos(2\pi f_\mathrm{c}n/f_\mathrm{s})$ with a random excitation sequence $e[n]$, adding an IID noise sequence $z[n]$, and passing it through an autoregressive filter.

The excitation sequence is modeled as a Gaussian random vector with periodically varying variance. 
The variance is non-zero only within short excitation time intervals, which creates the characteristic impulsive fault signature. 
Each fault signal includes a random initial shift, and the pulse timings are subject to random jitter. 

For unmodulated faults (e.g., outer race defects), the excitation sequence is defined as
\begin{equation}
    e[n] = A[n] \sum_k w_L\big[n-n_{0,\mathrm{f}}-kP_\mathrm{f}-\Delta_k\big],
\end{equation}
where $w_L[n]$ is a rectangular window of length $L$, $A[n]\sim\mathcal{N}(0,1)$ dictates the random amplitude, $n_{0,\mathrm{f}}\sim\mathcal{U}[0,P_\mathrm{f}-1]$ is the initial phase shift, and $\Delta_k\sim\mathcal{N}(0,\sigma_\Delta^2)$ represents the random jitter. 
The jitter variance $\sigma_\Delta^2$ is chosen such that $3\sigma_\Delta$ corresponds to a relative fraction $\Delta_{\mathrm{rel}}$ of the fault period $P_\mathrm{f}$. 

For modulated faults (e.g., inner race defects), the excitation is further multiplied by a Gaussian pulse train envelope $\sum_k \exp\big(-(n-kP_\mathrm{m}-n_{0,\mathrm{m}})^2/(2\sigma_\mathrm{m}^2)\big)$. 
Here, $P_\mathrm{m}=f_\mathrm{s}/f_\mathrm{m}$ is the modulation period, $n_{0,\mathrm{m}}\sim\mathcal{U}[0,P_\mathrm{m}-1]$ is the initial phase shift, and $\sigma_\mathrm{m}^2$ defines the load zone width. 
All simulation parameters are summarized in Table~\ref{tab:signal_sim}.
The noise is colored by an AR(6) filter with pole pairs $r_i\mathrm{e}^{\pm\mathrm{j}2\pi\vartheta_i}$, $r_i\in\{0.4,0.6,0.4\}$, $\vartheta_i\in\{0.01,0.13,0.25\}$.
All detectors use AR prewhitening of order $m=10$ with Yule--Walker estimates of the AR coefficients and a filter bank of 30 center frequencies and 5 bandwidths within the search ranges of Table~\ref{tab:signal_sim}, evaluated at 200 cyclic fault frequencies within $\pm1\,\%$ of the nominal value.
The pulse train (GLO-PT) and multiharmonic (GLO-MH) detectors use $K=5$ harmonics, $M=2$ sidebands for modulated faults, and the pulse width $\sigma_\mathrm{p}=P/50$, and the multiharmonic statistic is computed from the lowpass-filtered and decimated generalized envelope, which leaves it practically unchanged.

\begin{table}[htbp]
\caption{Specification of Signal Parameters}
\label{tab:signal_sim}
\centering
\begin{tabular}{@{}lll@{}}
\toprule
\textbf{Description} & \textbf{Parameter} & \textbf{Value} \\
\midrule
Sampling frequency & $f_\mathrm{s}$ & 2500 Hz \\
Data record length & $N$ & $2^{18}$ ($T=104.9$ s) \\
Shaft frequency & $f_\mathrm{shaft}$ & 0.64 Hz \\
Relative cyclic fault freq. & $F_\mathrm{f}=f_\mathrm{f}/f_\mathrm{shaft}$ & $6.17$ (OR), $8.83$ (IR) \\
Fault center frequency & $f_\mathrm{c}$ & 500 Hz \\
Fault bandwidth & $B$ & 125 Hz \\
Search range $f_\mathrm{c}$ & [$f_\mathrm{c,min}$,$f_\mathrm{c,max}$] & [200 Hz, 800 Hz]\\
Search range $B$ & [$B_\mathrm{min}$,$B_\mathrm{max}$] & [50 Hz, 300 Hz]\\
Relative jitter amount & $\Delta_{\mathrm{rel}}$ & 0.03 \\
Excitation length & $L$ & 3 (1.2 ms) \\
Cyclic modulation freq. & $f_\mathrm{m}$ & $f_\mathrm{shaft}$ \\
Load zone width & $\sigma_\mathrm{m}^2$ & $(P_\mathrm{m}/20)^2$\\
\bottomrule
\end{tabular}
\end{table}

The IID noise sequence $z[n]$ is sampled from either a standard Gaussian distribution, a moderately tailed logistic distribution, or a heavy-tailed Student's \textit{t} distribution with 3 degrees of freedom.
The SNR for the subsequent plots is computed by estimating the signal power conventionally via the sample variance and the noise power robustly using the squared median absolute deviation, scaled by $1.483$ before squaring to ensure consistency with the Gaussian variance \cite{zoubir2012robust}.

\begin{figure}[!t]
    \centering
    \includegraphics[width=1.0\linewidth]{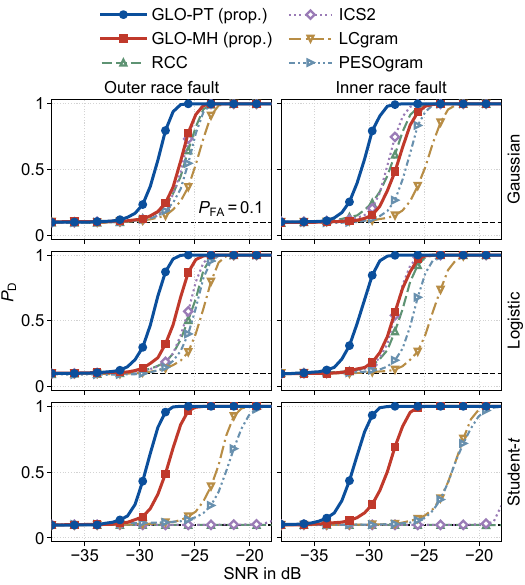}
    \caption{$P_\mathrm{D}$ against SNR for different noise scenarios (rows) and fault types (columns). Both GLO detectors assume logistic noise in all scenarios.}
    \label{fig:pd_vs_snr_grid}
\end{figure}

Fig.~\ref{fig:pd_vs_snr_grid} plots the probability of detection $P_\mathrm{D}$ against SNR for unmodulated outer race faults (left column) and modulated inner race faults (right column) and for the three different noise scenarios (rows), estimated using 1000 Monte Carlo trials per SNR.
The probability of false alarm $P_\mathrm{FA}$ is fixed at $0.1$, and the corresponding thresholds were calibrated using $\mathcal{H}_0$ noise-only data.
With a higher degree of non-Gaussianity, corresponding to the lower rows, the RCC and ICS2 methods, which are known to perform well under the Gaussian assumption, expectedly break down.
Despite assuming logistic noise, GLO-PT outperforms all reference methods in every scenario, whereas GLO-MH is on par with the RCC and ICS2 for modulated faults in non-heavy-tailed noise.

Although the proposed pulse train subspace results in better detection performance than the multiharmonic subspace, the optimization is more expensive.
For the parameters of the simulation study, i.e., the full bandpass filter bank and cyclic frequency grid, the complete pulse train detector, from the raw record to the maximized test statistic, takes $0.066$\,s for unmodulated and $0.26$\,s for modulated faults per record on an NVIDIA RTX A6000 GPU, while the multiharmonic detector takes $0.014$\,s in both cases (medians over repeated runs with standard deviations below $0.01$\,s).
On a CPU (Intel Xeon Gold 6330N, 28 threads), the respective runtimes are $0.43$\,s and $2.9$\,s for the pulse train detector and $0.12$\,s for the multiharmonic detector.
Both detectors thus run far faster than real time for a $104.9$\,s record.
However, many practical applications require the continuous monitoring of multiple bearings, which makes the multiharmonic subspace, about 5 (unmodulated) to 20 (modulated) times faster on the GPU, an attractive choice in such scenarios.

\subsection{Real-World Data}
\input{table_periods}
We evaluate the proposed GLO detector on a real-world dataset comprising mechanical vibration sensor data from the rolling bearings of an industrial rail-mounted crane.
The bearings are Schaeffler Type 22332-BE-XL, and their characteristic frequencies match those of the simulation study listed in Table~\ref{tab:signal_sim}.
Each record comprises $N=2^{18}$ samples.
During the considered outer race fault incident, the sampling rate was changed from $10$\,kHz to $5$\,kHz on day 35 and to $2.5$\,kHz on day 60 (days relative to the first record), increasing the observation time from $26$\,s to $52$\,s and $105$\,s, respectively.
After maintenance, the fault disappears, and the subsequent 239 records (days 211 to 625) are used as $\mathcal{H}_0$ reference data.
All detectors use the bandpass search ranges of the simulation study.

\begin{figure}[!t]
    \centering
    \includegraphics[width=1.0\linewidth]{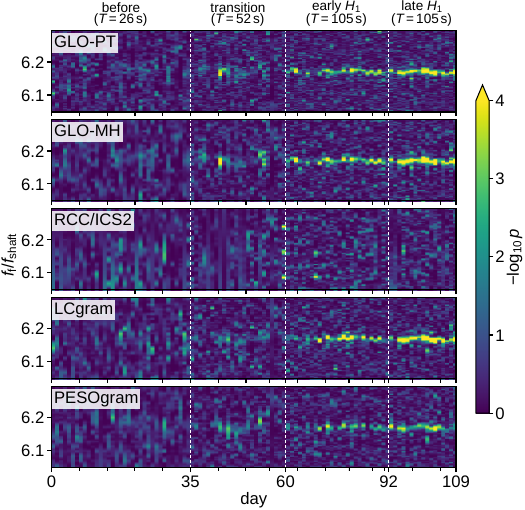}
    \caption{Significance $-\log_{10}p$ of the normalized test statistics over time and normalized cyclic fault frequency for the early phase (days 0 to 109) of a real-world outer race fault. Dashed lines mark the period boundaries of Table~\ref{tab:periods}, the first two of which coincide with changes of the sampling rate and thus of the observation time $T$.}
    \label{fig:real_world_comp}
\end{figure}

We define the fault band as the cyclic fault frequencies within $\pm0.5\,\%$ of the nominal value $F_\mathrm{f}f_\mathrm{shaft}$, and the off-band region as those deviating by more than $0.75\,\%$, for which the search range is widened to $\pm2\,\%$.
To compare the methods on a common, calibrated scale, each statistic is first normalized per record by the median and the median absolute deviation of its off-band region.
Here, all statistics are evaluated per cyclic fault frequency, i.e., without the summation or maximization over $f_\mathrm{f}$ in Table~\ref{tab:benchmarks}, where the RCC and the ICS2 coincide.
Each normalized value is then mapped to its $p$-value with respect to all normalized values of the same method in the $\mathcal{H}_0$ records.
This calibration is important because the reference statistics, in particular the PESOgram, have more heavy-tailed $\mathcal{H}_0$ distributions than the GLO statistic, so that equal normalized values do not imply equal significance.
Fig.~\ref{fig:real_world_comp} shows the resulting significance $-\log_{10}p$ over time and normalized cyclic fault frequency for the early phase of the incident.
From day 60 on, the fault line at $f_\mathrm{f}/f_\mathrm{shaft}\approx6.17$ is visible for both GLO detectors, the LCgram, and the PESOgram, whereas the joint RCC/ICS2 statistic reveals it only sporadically.
Before, in the transition period with $52$\,s records, the fault appears only intermittently, and it cannot be resolved in the $26$\,s records.

For a quantitative comparison, the detection statistic of each record is, in line with Table~\ref{tab:benchmarks}, the sum of its normalized statistic over the fault band for the RCC and the maximum within the fault band for all other methods, and the thresholds are calibrated on the $\mathcal{H}_0$ records for a given $P_\mathrm{FA}$.
Table~\ref{tab:periods} reports the area under the receiver operating characteristic curve (AUC) and $P_\mathrm{D}$ at $P_\mathrm{FA}=0.01$ for fixed periods of the incident with 24, 26, and 41 records (best values in bold), together with the day on which an online monitor would raise an alarm, i.e., when at least 3 of the last 5 records exceed the threshold.
This alarm rule is never triggered by any method within the $\mathcal{H}_0$ records.
In the transition period, no method detects the fault reliably.
In the first month after the fault is established (early $\mathcal{H}_1$), where the fault is still weak, both GLO detectors achieve the highest AUC and $P_\mathrm{D}$ and raise the alarm first, followed by the LCgram and the PESOgram, while the RCC and the ICS2 almost never detect the fault at this low false alarm rate.
Once the fault has fully developed (late $\mathcal{H}_1$), all methods except the RCC and the ICS2 detect it reliably.

Compared to the simulation study, the advantage of the GLO detectors over the reference methods is smaller on the real-world data.
We attribute this to deviations from our low SNR assumption.
The fault signal is more heavy-tailed than Gaussian, which favors logarithmic compression as in the LCgram, and individual fault impulses can exceed the noise level, so that the weak signal assumption of the local test does not hold perfectly.
Nevertheless, because the GLO statistic accumulates the information of all fault periods within a record, the GLO detectors still achieve the highest AUC and $P_\mathrm{D}$ and the earliest alarms.

%% file: table_periods.tex
\begin{table}[!t]
\centering
\caption{Detection Performance on Real-World Data}
\label{tab:periods}
\setlength{\tabcolsep}{2.8pt}
\begin{tabular}{@{}lccccccc@{}}
\toprule
 & \multicolumn{2}{c}{transition} & \multicolumn{2}{c}{early $\mathcal{H}_1$} & \multicolumn{2}{c}{late $\mathcal{H}_1$} & alarm \\
 & \multicolumn{2}{c}{days 35--59} & \multicolumn{2}{c}{days 60--91} & \multicolumn{2}{c}{days 92--147} & day \\
\cmidrule(lr){2-3} \cmidrule(lr){4-5} \cmidrule(lr){6-7}
 & AUC & $P_\mathrm{D}$ & AUC & $P_\mathrm{D}$ & AUC & $P_\mathrm{D}$ & \\
\midrule
GLO-PT   & \textbf{0.64} & \textbf{0.08} & \textbf{0.92} & \textbf{0.50} & \textbf{1.00} & \textbf{0.95} & 71 \\
GLO-MH   & 0.59 & \textbf{0.08} & \textbf{0.92} & 0.46 & \textbf{1.00} & \textbf{0.95} & \textbf{70} \\
RCC      & \textbf{0.64} & 0.00 & 0.62 & 0.00 & 0.66 & 0.07 & -- \\
ICS2     & 0.56 & 0.04 & 0.76 & 0.04 & 0.78 & 0.10 & -- \\
LCgram   & 0.60 & 0.00 & 0.87 & 0.35 & 0.99 & \textbf{0.95} & 75 \\
PESOgram & 0.52 & \textbf{0.08} & 0.75 & 0.27 & 0.96 & 0.73 & 78 \\
\bottomrule
\end{tabular}
\end{table}

%% file: conclusion.tex
This paper derives a model-based, end-to-end rolling bearing fault detector using the principle of the generalized locally optimum (GLO) test.
The resulting GLO detector naturally splits into two parts: generalized envelope extraction and parameter optimization.
The generalized envelope, formally defined in terms of first- and second-order local statistics, can be computed under practical noise assumptions using convolutions and scalar nonlinearities.
Subsequently, during parameter optimization, a (potentially modulated) periodic signal is fitted to the extracted generalized envelope, yielding the GLO test statistic as the optimal objective function value.
In realistic simulations, the GLO pulse train detector outperforms conventional bearing fault detection methods, especially in non-Gaussian noise environments.
Additionally, its practical applicability is validated using real-world industrial bearing fault data, and future work will extend this validation to further incidents, in particular modulated faults.

%% file: acknowledgements.tex
We are grateful to Fabian Stöttner and Dietmar Stelzmüller for providing the real-world sensor data.
We sincerely thank Bernhard Plaimer for stimulating discussions and constructive suggestions that helped shape this study.
The financial support by the Austrian Federal Ministry of Economy, Energy and Tourism, the National Foundation for Research, Technology and Development and the Christian Doppler Research Association is gratefully acknowledged.

%% file: appendix.tex
\section{Signal Covariance Structure}
\label{app:cov_derivation}
Let $\mathbf{s} = \mathbf{H}\mathbf{e}$, where $\mathbf{e} = [e[0], \dots, e[N-1]]^T$ is the random excitation and $\mathbf{H}$ is the Toeplitz convolution matrix constructed from $h[n]$. 
The signal covariance is defined with respect to the latent random vector $\boldsymbol{\zeta}$, such that $\mathbf{C}_\mathbf{s} = \mathbb{E}_{\boldsymbol{\zeta}}\{\mathbf{s}\mathbf{s}^T\} - \mathbb{E}_{\boldsymbol{\zeta}}\{\mathbf{s}\}\mathbb{E}_{\boldsymbol{\zeta}}\{\mathbf{s}\}^T$.
Below, we omit the subscript $\boldsymbol{\zeta}$ of $\mathbb{E}\{\cdot\}$.
To satisfy $\mathbb{E}\{\mathbf{s}\} = \mathbf{0}$ and $\mathbf{C}_\mathbf{s} = \mathbf{H}\mathbf{D}\mathbf{H}^T$, we require $\mathbf{H}\mathbb{E}\{\mathbf{e}\} \approx \mathbf{0}$ and $\mathbf{H}\mathbf{C}_\mathbf{e}\mathbf{H}^T\approx\mathbf{H}\mathbf{D}\mathbf{H}^T$ with diagonal $\mathbf{D}$, where $\mathbf{C}_\mathbf{e} = \mathbb{E}\{\mathbf{e}\mathbf{e}^T\} - \mathbb{E}\{\mathbf{e}\}\mathbb{E}\{\mathbf{e}\}^T$ is the excitation covariance.
We denote the probability mass function of the random jitter $\Delta_k$ as $p_\Delta(\Delta_k)$ and analyze $C_e[n,m]$ for the following three models.

\subsection{Random Amplitude and Timing Jitter}
In this model, $\boldsymbol{\zeta}$ includes both the random amplitudes $A_k$ and timing jitters $\Delta_k$ \cite{lindenberger2024detection}. 
For $e[n] = \sum_k A_k \delta[n - n_0 - kP - \Delta_k]$, where $A_k \sim \mathcal{N}(0, 1)$ and $\Delta_k\sim p_\Delta(\Delta_k)$, we have $\mathbb{E}\{e[n]\} = 0$
and applying $\mathbb{E}\{A_k A_l\} = \delta[k-l]$ the covariance is given by $C_e[n,m] = \sum_k \mathbb{E}\{\delta[n - n_0 - kP - \Delta_k] \delta[m - n_0 - kP - \Delta_k]\}$.
For $n \neq m$, the discrete delta product is zero. Evaluating at $n = m$ provides the diagonal elements $d[n] = \sum_k p_\Delta(n - n_0 - kP)$.

\subsection{Timing Jitter Only}
Here, $\boldsymbol{\zeta}$ consists solely of the jitters $\Delta_k$, and $e[n] = \sum_k \delta[n - n_0 - kP - \Delta_k]$.
Let $\mathbf{p}_k$ with entries $p_k[n]=p_\Delta(n - n_0 - kP)$ denote the jitter distribution of the $k$th impact.
Then $\mathbb{E}\{\mathbf{e}\}=\sum_k\mathbf{p}_k$ and, by independence of the jitters, $\mathbf{C}_\mathbf{e}=\mathrm{diag}(\sum_k\mathbf{p}_k)-\sum_k\mathbf{p}_k\mathbf{p}_k^T$.
Neither the mean nor the rank-one terms are small, since $\|\mathbf{p}_k\mathbf{p}_k^T\|_2=\|\mathbf{p}_k\|_2^2$ is of the same order as the diagonal.
However, both enter $\mathbb{E}\{\mathbf{s}\}$ and $\mathbf{C}_\mathbf{s}$ only through $\mathbf{H}\mathbf{p}_k$, whose spectrum is the frequency response of $h[n]$ multiplied by the characteristic function $\Phi_\Delta(f)$ of the jitter.
If the jitter spreads over several periods of the carrier, $\Phi_\Delta(f)$ vanishes in the passband of $h[n]$.
Then $\mathbf{H}\mathbf{p}_k\approx\mathbf{0}$, and thus $\mathbb{E}\{\mathbf{s}\}\approx\mathbf{0}$ and $\mathbf{C}_\mathbf{s}\approx\mathbf{H}\mathbf{D}\mathbf{H}^T$ with the same $d[n]$ as in the previous model.
For instance, Gaussian jitter yields $|\Phi_\Delta(f)|=\exp(-2\pi^2\sigma_\Delta^2f^2/f_\mathrm{s}^2)<10^{-5}$ within $f_\mathrm{c}\pm B/2$ for the parameters in Table~\ref{tab:signal_sim}.

\subsection{Finite-Width Impacts}
For this extended-duration model, $\boldsymbol{\zeta}$ contains the discrete white noise sequence $A[n]$ and the jitters $\Delta_k$. 
The sequence $A[n] \sim \mathcal{N}(0,1)$ is a stationary random signal that is gated by the rectangular windows. 
With $e[n] = \sum_k A[n] w_L[n - n_0 - kP - \Delta_k]$, we have $\mathbb{E}\{e[n]\} = 0$. 
Substituting the white noise autocorrelation $\mathbb{E}\{A[n]A[m]\} = \delta[n-m]$ gives $C_e[n,m] = \delta[n-m] d[n]$, where
\begin{equation}
    d[n] = \mathbb{E}\left\{ \left( \sum_k w_L[n - n_0 - kP - \Delta_k] \right)^2 \right\},
\end{equation}
showing that the covariance matrix of the excitation is again a diagonal matrix.

\section{Parameter Optimization}
\subsection{Least Squares Equivalence}\label{app:ls_equivalence}
To compute the GLO statistic \eqref{equ:GLO_general_result} efficiently, we can alternatively frame the parameter optimization as the constrained least-squares (LS) problem
\begin{equation}
    \hat{\boldsymbol{\eta}} = \arg\min_{\boldsymbol{\eta}} \|\Tilde{\mathbf{y}} - \Tilde{\mathbf{d}}\|_2^2 \hspace{0.5cm}\text{s.t.}\hspace{0.5cm} \mathbf{d} \ge \mathbf{0},
    \label{equ:LS_formulation}
\end{equation}
an equivalence we establish as follows.
The GLO statistic in \eqref{equ:GLO_general_result} is scale-invariant and depends exclusively on the direction of $\Tilde{\mathbf{d}}$ \cite{Ramirez2023}. 
To relate the magnitude-dependent LS objective to the scale-invariant GLO objective, we first render the LS objective scale-invariant by separating the scale from the direction and optimizing it in closed form. 

Importantly, eliminating the scale from the objective requires that the underlying set of feasible signals $\mathbf{d}$ be scale-invariant \cite{boyd2004convex}. 
For the linear model \eqref{equ:diag_param_linear} subject to the non-negativity constraint $\mathbf{d} \ge \mathbf{0}$, an arbitrary scaling by $c \ge 0$ yields $c\mathbf{d} = \boldsymbol{\Phi}(c\boldsymbol{\alpha}) \ge \mathbf{0}$. 
Because this scaled vector can be generated by simply scaling the underlying parameters to $c\boldsymbol{\alpha}$, the feasible set remains closed under non-negative scaling. 
This scale invariance also holds for the bilinear model \eqref{equ:diag_param_bilinear}, as scaling a valid signal by $c \ge 0$ yields a vector $c\mathbf{d} \ge \mathbf{0}$ that can be absorbed into one of the parameter vectors (e.g., generating the scaled signal via $c\boldsymbol{\alpha}_\mathrm{f}$ and $\boldsymbol{\alpha}_\mathrm{m}$).

Because the transformation $\mathbf{C}_\mathbf{y}^{1/2}$ used to derive \eqref{equ:norm_statistic_prew} is linear, the feasible space for the transformed vector $\Tilde{\mathbf{d}}$ retains this scale invariance. 
Consequently, any valid signal $\Tilde{\mathbf{d}}$ can be decoupled into a non-negative scale $\rho \ge 0$ and a unit-norm direction $\mathbf{u}$, with $\|\mathbf{u}\|_2 = 1$ \cite{luenberger1997optimization}. 
Expanding the LS objective yields $\|\Tilde{\mathbf{y}} - \rho\mathbf{u}\|_2^2 = \|\Tilde{\mathbf{y}}\|_2^2 - 2\rho\Tilde{\mathbf{y}}^T\mathbf{u} + \rho^2$.
For a given direction $\mathbf{u}$, the scale that minimizes this cost is easily found by setting the derivative to zero, yielding $\rho^* = \max(0, \Tilde{\mathbf{y}}^T\mathbf{u})$. Inserting this optimal scale back provides the scale-invariant LS objective
\begin{equation}
    \min_{\rho \ge 0} \|\Tilde{\mathbf{y}} - \rho\mathbf{u}\|_2^2 = \|\Tilde{\mathbf{y}}\|_2^2 - \left[ \max(0, \Tilde{\mathbf{y}}^T\mathbf{u}) \right]^2.
    \label{equ:LS_cone_minimized}
\end{equation}
To detect a fault signal, the optimization must find a feasible vector $\Tilde{\mathbf{d}} \neq \mathbf{0}$ that reduces the constrained LS cost in \eqref{equ:LS_formulation} below the observation energy $\|\Tilde{\mathbf{y}}\|_2^2$ (or the GLO objective above zero). 
This reduction only occurs if the projection is positive ($\Tilde{\mathbf{y}}^T\mathbf{u} > 0$). 
In this regime, the max operator evaluates to the projection itself, and minimizing the LS cost becomes mathematically identical to maximizing the squared projection $(\Tilde{\mathbf{y}}^T\mathbf{u})^2$. 
Because the projection is strictly positive, this is equivalent to maximizing the projection itself, $\Tilde{\mathbf{y}}^T\Tilde{\mathbf{d}}/\|\Tilde{\mathbf{d}}\|_2$. 

Therefore, the constrained LS formulation \eqref{equ:LS_formulation} yields the same $\hat{\boldsymbol{\eta}}$ as maximizing the GLO statistic \cite{scharf1994matched}, so that established LS algorithms can be used.

\begin{algorithm}[t]
\caption{Parameter Optimization for Unmodulated Faults}
\label{alg:unmodulated}
\begin{algorithmic}[1]
\Require 
    $\mathbf{y}$, $\boldsymbol{\Phi}$, $\mathbf{C}_\mathbf{y}$, $\mathrm{max\_iter}$, grid $\{(f_\mathrm{c}, B, f_\mathrm{f})\}$
\Ensure 
    GLO statistic $T_\mathrm{GLO}$

\For{each $\{(f_\mathrm{c}, B, f_\mathrm{f})\}$} \Comment{Computed in parallel}
    \State $\hat{\boldsymbol\alpha} \gets \mathrm{FISTA}(\mathbf{y},\mathbf{C}_\mathbf{y},\boldsymbol{\Phi},\mathbf{1},\mathrm{max\_iter})$
    \State $\overline{T}_\mathrm{LO} \gets \frac{\mathbf{y}^T\boldsymbol{\Phi}\hat{\boldsymbol\alpha}}{\sqrt{\hat{\boldsymbol\alpha}^T \mathbf{G} \hat{\boldsymbol\alpha}}}$ 
\EndFor

\State \Return $T_\mathrm{GLO} = \max \overline{T}_\mathrm{LO}(f_\mathrm{c}, B, f_\mathrm{f})$
\end{algorithmic}
\end{algorithm}

\begin{algorithm}[t]
\caption{Parameter Optimization for Modulated Faults}
\label{alg:modulated}
\begin{algorithmic}[1]
\Require 
    $\mathbf{y}$, $\boldsymbol{\Phi}_\mathrm{f}$, $\boldsymbol{\Phi}_\mathrm{m}$, $\mathbf{C}_\mathbf{y}$, $\mathrm{outer\_iter}$, $\mathrm{inner\_iter}$, grid $\{(f_\mathrm{c}, B, f_\mathrm{f})\}$
\Ensure 
    GLO statistic $T_\mathrm{GLO}$

\For{each $\{(f_\mathrm{c}, B, f_\mathrm{f})\}$} \Comment{Computed in parallel}
    \State $\hat{\boldsymbol\alpha}_\mathrm{f} \gets \mathbf{1} / \|\mathbf{1}\|_2$, \ $\hat{\boldsymbol\alpha}_\mathrm{m} \gets \mathbf{1}$
    
    \For{$\mathrm{iter\_out} = 1, \dots, \mathrm{outer\_iter}$}
        
        \State $\widetilde{\boldsymbol{\Phi}}_\mathrm{f} \gets \mathrm{diag}(\boldsymbol{\Phi}_\mathrm{m} \hat{\boldsymbol\alpha}_\mathrm{m})\boldsymbol{\Phi}_\mathrm{f}$
        \State $\hat{\boldsymbol\alpha}_\mathrm{f} \gets \mathrm{FISTA}(\mathbf{y},\mathbf{C}_\mathbf{y},\widetilde{\boldsymbol{\Phi}}_\mathrm{f},\hat{\boldsymbol\alpha}_\mathrm{f},\mathrm{inner\_iter})$
        \State $\hat{\boldsymbol\alpha}_\mathrm{f} \gets \hat{\boldsymbol\alpha}_\mathrm{f} / \|\hat{\boldsymbol\alpha}_\mathrm{f}\|_2$
        \State $\widetilde{\boldsymbol{\Phi}}_\mathrm{m} \gets \mathrm{diag}(\boldsymbol{\Phi}_\mathrm{f} \hat{\boldsymbol\alpha}_\mathrm{f})\boldsymbol{\Phi}_\mathrm{m}$
        \State $\hat{\boldsymbol\alpha}_\mathrm{m} \gets \mathrm{FISTA}(\mathbf{y},\mathbf{C}_\mathbf{y},\widetilde{\boldsymbol{\Phi}}_\mathrm{m},\hat{\boldsymbol\alpha}_\mathrm{m},\mathrm{inner\_iter})$
    \EndFor
    \State $\hat{\mathbf{d}}\gets(\boldsymbol{\Phi}_\mathrm{f}\hat{\boldsymbol\alpha}_\mathrm{f})\odot(\boldsymbol{\Phi}_\mathrm{m}\hat{\boldsymbol\alpha}_\mathrm{m})$
    \State $\overline{T}_\mathrm{LO} \gets \frac{\mathbf{y}^T\hat{\mathbf{d}}}{\sqrt{\hat{\mathbf{d}}^T\mathbf{C}_\mathbf{y}\hat{\mathbf{d}}}}$
\EndFor

\State \Return $T_\mathrm{GLO} = \max \overline{T}_\mathrm{LO}(f_\mathrm{c}, B, f_\mathrm{f})$
\end{algorithmic}
\end{algorithm}

\subsection{Unmodulated Faults}\label{app:param_optim_unmodulated}
\subsubsection{Optimization}
For unmodulated faults and under the assumption that all entries in $\boldsymbol{\Phi}$ are non-negative, estimating the fault envelope requires solving $\hat{\boldsymbol\alpha} = \arg\min_{\boldsymbol\alpha \geq \mathbf{0}} J(\boldsymbol\alpha)$ with the non-negative LS objective
\begin{equation}
    J(\boldsymbol\alpha) = \frac{1}{2} \left\| \mathbf{C}_\mathbf{y}^{-1/2}\mathbf{y} - \mathbf{C}_\mathbf{y}^{1/2}\boldsymbol{\Phi}\boldsymbol\alpha \right\|_2^2.
    \label{equ:expanded_J}
\end{equation}
Taking the derivative of \eqref{equ:expanded_J} with respect to $\boldsymbol\alpha$ yields the gradient $\nabla_{\boldsymbol\alpha}J(\boldsymbol\alpha) = \boldsymbol{\Phi}^T\mathbf{C}_\mathbf{y}\boldsymbol{\Phi}\boldsymbol\alpha - \boldsymbol{\Phi}^T\mathbf{y}$.
The PGD algorithm minimizes this objective by taking steps in the direction of the negative gradient, followed by a projection onto the non-negative orthant via the element-wise ramp function, yielding $\hat{\boldsymbol\alpha}^{(i+1)} = \max(\mathbf{0}, \hat{\boldsymbol\alpha}^{(i)} - \tau \nabla_{\boldsymbol\alpha}J(\hat{\boldsymbol\alpha}^{(i)}))$.
To guarantee convergence, the step size is set to the inverse of the Lipschitz constant of the gradient, $\tau=1/\lambda_{\max}(\mathbf{G})$, where $\mathbf{G} = \boldsymbol{\Phi}^T\mathbf{C}_\mathbf{y}\boldsymbol{\Phi}$ is the Gram matrix \cite{bubeck2015convex}.
FISTA \cite{beck2009fast} applies the same projected gradient step at the extrapolated point $\mathbf{z}^{(i)}=\hat{\boldsymbol\alpha}^{(i)}+\frac{t_i-1}{t_{i+1}}(\hat{\boldsymbol\alpha}^{(i)}-\hat{\boldsymbol\alpha}^{(i-1)})$ instead of $\hat{\boldsymbol\alpha}^{(i)}$, where $t_{i+1}=(1+\sqrt{1+4t_i^2})/2$ and $t_1=1$.
Because the momentum can overshoot, it is reset ($t_{i+1}=1$) whenever the step $\hat{\boldsymbol\alpha}^{(i+1)}-\hat{\boldsymbol\alpha}^{(i)}$ points uphill, i.e., has a positive inner product with $\mathbf{z}^{(i)}-\hat{\boldsymbol\alpha}^{(i+1)}$, which equals $\tau\nabla_{\boldsymbol\alpha}J(\mathbf{z}^{(i)})$ if the projection is inactive \cite{odonoghue2015adaptive}.
Starting from $\hat{\boldsymbol\alpha}^{(0)}=\mathbf{1}$, we run 100 FISTA iterations, as outlined in Algorithm~\ref{alg:unmodulated}.

\subsubsection{Efficient Implementation}
As $N$ is large, we avoid constructing the $N \times q$ matrix $\boldsymbol{\Phi}$ and the $N \times N$ matrix $\mathbf{C}_\mathbf{y}$ and perform all iterations in the $q$-dimensional parameter space, exploiting the structure of \eqref{equ:pulse_train_basis}.

First, we precompute the target projection vector $\boldsymbol{v} = \boldsymbol{\Phi}^T\mathbf{y}$. 
Because the columns of $\boldsymbol{\Phi}$ represent shifted periodic pulse trains, its transpose operation essentially acts as a matched filter. 
Therefore, $\boldsymbol{v}$ can be efficiently evaluated by convolving the signal $\mathbf{y}$ with the time-reversed pulse shape $s_\mathrm{p}[-n]$ (which is symmetric), and subsequently sampling the result using a sparse matrix multiplication at the specific pulse indices.

Second, the system Gram matrix $\mathbf{G}$ exhibits a circulant structure. 
The base matrix $\boldsymbol{\Phi}$ consists of periodically shifted pulses, and the covariance matrix $\mathbf{C}_\mathbf{y}$ is Toeplitz. 
Consequently, evaluating the matrix-vector product $\mathbf{G}\boldsymbol\alpha$ required for the gradient is equivalent to the circular convolution of the matrix's first column, $\mathbf{c}$, with the parameter vector $\boldsymbol\alpha$, yielding $\mathbf{G}\boldsymbol\alpha = \mathbf{c} \circledast \boldsymbol\alpha$.
The vector $\mathbf{c}$ represents the combined autocorrelation $(N/P) \cdot (r_y[n] \ast r_{s_\mathrm{p}}[n])$, sampled at the lags $kP/K'$ and summed over lags that differ by multiples of $P$, where $N/P$ is the number of pulses per basis vector, $P/K'$ is the shift between two columns in $\boldsymbol{\Phi}$, $r_y$ the autocorrelation of $y[n]$, and $r_{s_\mathrm{p}}[n]$ the autocorrelation of $s_\mathrm{p}[n]$. 

By precomputing $\boldsymbol{v}$ and $\mathbf{c}$, the FISTA inner loop can be reduced to a circular convolution that can be efficiently computed via the FFT \cite{Cooley1965anal}, decoupling the optimization speed from the original sequence length $N$.

\subsection{Modulated Faults}\label{app:param_optim_modulated}

\subsubsection{Parameter Optimization}
For modulated faults, estimating the envelopes requires solving $\arg\min_{\boldsymbol\alpha_\mathrm{f},\boldsymbol\alpha_\mathrm{m} \geq \mathbf{0}}J(\boldsymbol\alpha_\mathrm{f},\boldsymbol\alpha_\mathrm{m})$ with the non-negative bilinear LS objective $J(\boldsymbol\alpha_\mathrm{f},\boldsymbol\alpha_\mathrm{m})= \frac{1}{2} \| \mathbf{C}_\mathbf{y}^{-1/2}\mathbf{y} - \mathbf{C}_\mathbf{y}^{1/2}\mathbf{d} \|_2^2$ and $\mathbf{d}$ from \eqref{equ:diag_param_bilinear}.
To solve this optimization problem, we employ an alternating non-negative LS framework. 
By fixing the modulation envelope $\mathbf{s}_\mathrm{m} = \boldsymbol{\Phi}_\mathrm{m}\boldsymbol\alpha_\mathrm{m}$, the optimization with respect to $\boldsymbol\alpha_\mathrm{f}$ becomes a linear problem using the combined basis $\widetilde{\boldsymbol{\Phi}}_\mathrm{f} = \mathrm{diag}(\mathbf{s}_\mathrm{m})\boldsymbol{\Phi}_\mathrm{f}$, which leads to the gradient $\nabla_{\boldsymbol\alpha_\mathrm{f}}J = \widetilde{\boldsymbol{\Phi}}_\mathrm{f}^T \mathbf{C}_\mathbf{y} \widetilde{\boldsymbol{\Phi}}_\mathrm{f} \boldsymbol\alpha_\mathrm{f} - \widetilde{\boldsymbol{\Phi}}_\mathrm{f}^T \mathbf{y}$.
Once the fault envelope parameters are updated via FISTA, the roles are reversed, and the modulation envelope parameters are updated by fixing the fault envelope.
To resolve the scale ambiguity of bilinear models, where multiplying one vector by a scalar and dividing the other by the same scalar yields an identical model, the fault parameter vector $\boldsymbol\alpha_\mathrm{f}$ is normalized to unit length at the end of its update step.
We use 5 outer iterations with 30 FISTA iterations each, as outlined in Algorithm~\ref{alg:modulated}.

\subsubsection{Efficient Implementation}
To avoid having to recompute vectors and matrices of length $N$ at every inner iteration, we again exploit the structure of the pulse train subspace \eqref{equ:pulse_train_basis}, and perform the iterations in the restricted parameter space. 

First, considering the projection vector $\mathbf{v}_\mathrm{f} = (\mathrm{diag}(\boldsymbol{\Phi}_\mathrm{m}\boldsymbol\alpha_\mathrm{m})\boldsymbol{\Phi}_\mathrm{f})^T \mathbf{y}$ and swapping the order of summations allows the components of $\boldsymbol\alpha_\mathrm{m}$ to be pulled outside the temporal projection. 
This enables the definition of an interaction matrix $\mathbf{W}$ of size $q_\mathrm{f} \times q_\mathrm{m}$ with the entries $W_{i,j} = \sum_{n} y[n] \Phi_{\mathrm{f}}[n, i] \Phi_{\mathrm{m}}[n, j]$.
Once this interaction matrix is precomputed offline, the projection vectors inside the inner loops are obtained via matrix-vector multiplications in the parameter space such that $\mathbf{v}_\mathrm{f} = \mathbf{W}\boldsymbol\alpha_\mathrm{m}$ and $\mathbf{v}_\mathrm{m} = \mathbf{W}^T\boldsymbol\alpha_\mathrm{f}$.

Second, evaluating the dynamically weighted Gram matrix $\widetilde{\mathbf{G}}_\mathrm{f} = \widetilde{\boldsymbol{\Phi}}_\mathrm{f}^T \mathbf{C}_\mathbf{y} \widetilde{\boldsymbol{\Phi}}_\mathrm{f}$ exactly requires computing $N$-dimensional cross-terms weighted by the modulation envelope $\mathbf{s}_\mathrm{m} = \boldsymbol{\Phi}_\mathrm{m}\boldsymbol\alpha_\mathrm{m}$. 
To efficiently approximate this, we exploit two structural properties. 
First, the noise covariance $\mathbf{C}_\mathbf{y}$ exhibits a narrow autocorrelation width compared to the modulation period. 
Within the localized support of $\mathbf{C}_\mathbf{y}$, the slowly varying modulation is effectively constant, collapsing the cross-term weights into a local squared amplitude $s_\mathrm{m}[n]^2$. 
Second, the fault and modulation frequencies are typically not integer multiples. 
Over a sufficiently long observation window $N$, the periodic unweighted fault pulses and the squared modulation envelope are therefore temporally uncorrelated. 
Consequently, the time average of their product asymptotically factors into the product of their individual time averages.
This allows us to approximate the effect of the squared modulation component as a scalar factor, yielding
\begin{equation}
    \widetilde{\mathbf{G}}_\mathrm{f} \approx \beta_\mathrm{m} \left( \boldsymbol{\Phi}_\mathrm{f}^T \mathbf{C}_\mathbf{y} \boldsymbol{\Phi}_\mathrm{f} \right), \quad \text{where} \quad \beta_\mathrm{m} = \frac{1}{N}\|\boldsymbol{\Phi}_\mathrm{m}\boldsymbol\alpha_\mathrm{m}\|_2^2.
\end{equation}
As in the unmodulated case, $\boldsymbol{\Phi}_\mathrm{f}^T \mathbf{C}_\mathbf{y} \boldsymbol{\Phi}_\mathrm{f}$ is circulant, enabling matrix-vector multiplication via FFT. 
Similarly, in $\|\boldsymbol{\Phi}_\mathrm{m}\boldsymbol\alpha_\mathrm{m}\|_2^2 = \boldsymbol\alpha_\mathrm{m}^T\boldsymbol{\Phi}_\mathrm{m}^T\boldsymbol{\Phi}_\mathrm{m}\boldsymbol\alpha_\mathrm{m}$, the matrix $\boldsymbol{\Phi}_\mathrm{m}^T\boldsymbol{\Phi}_\mathrm{m}$ is also circulant.
Its first row can be precomputed for circular convolution with $\boldsymbol\alpha_\mathrm{m}$. 
Thus, the inner FISTA loop operates entirely in the reduced parameter space without materializing arrays of length $N$.